\documentclass{aa}
\usepackage[varg]{txfonts}
\usepackage{natbib}
\usepackage{graphicx}
\usepackage{amsmath}
\usepackage[normalem]{ulem}
\usepackage{subcaption}
\usepackage{booktabs}
\usepackage{multirow}
\usepackage[hidelinks]{hyperref}

\begin{document}
\title{On the impact of rotation on surface convection in intermediate-type stars}

\author{Y.\ Zhang\inst{1,2,7}
\and T.\ Cai\inst{1}
\and D.\ Fabbian \inst{2,3}
\and F.\ Kupka\inst{2,3,4}
\and A.\ Caldiroli  \inst{2,5}
\and K.L.\ Chan  \inst{6}
\and O.\ Koch \inst{2,4}
\and H.J.\ Muthsam\inst{2}
}
\institute{State Key Laboratory of Lunar and Planetary Sciences, Macau University of Science and Technology, Macau, People's Republic of China
\and Faculty of Mathematics, Oskar-Morgenstern-Platz 1, Univ. of Vienna, Vienna, Austria
\and Faculty Comp. Science and Appl. Math., Univ. of Applied Sciences Technikum Wien, H\"ochst\"adtplatz 6, A-1200 Wien, Austria
\and Wolfgang-Pauli-Institute c/o Faculty of Mathematics, University of Vienna, Oskar-Morgenstern-Platz 1, A-1090 Wien, Austria
\and Como Lake Center for Astrophysics (CLAP), DiSAT, Università degli Studi dell'Insubria, via Valleggio 11, 22100 Como, Italy
\and Department of Engineering Science, Faculty of Innovation Engineering, Macau University of Science and Technology, Macau, People's Republic of China
\and Research Platform MMM -- ``Mathematics-Magnetism-Materials'', c/o Faculty of Mathematics, University of Vienna, Oskar-Morgenstern-Platz 1, A-1090 Wien, Austria
}

\date{Received xxx / Accepted xxx }
        
\abstract
{Rotation plays a dominant role in the morphology of convective flows in stars. However, for the Sun and solar-type stars,
its effects are typically neglected in radiation hydrodynamical models of the surface layers of these objects.}
{A qualitative and quantitative numerical study could help to clarify whether this approximation is justified. We aim to develop a rotating radiative hydrodynamic model to study surface convection in stars and explore the influence of rotation on velocity fields and $p$-mode excitation in the framework of open in- and outflow boundary conditions.}
{Using the ANTARES radiation hydrodynamics code, we perform three-dimensional simulations of surface convection in the Sun, applying both realistic and artificially enhanced rotation rates. These simulations are conducted in the f-plane approximation across several colatitudes to investigate the thermodynamic properties and mean velocity fields of the models.}
{Our results show that weak rotation has a limited impact on the thermal and dynamic structure of surface convection. In contrast, more rapid rotation significantly alters the convective dynamics, particularly the zonal velocity profiles across latitudes. At the equator, a linear increase in zonal velocity with height emerges under strong rotational influence. Additionally, the kinetic energy flux near the bottom of the convection zone is notably affected by rotation due to a reduced asymmetry between up- and downflows under Coriolis forcing. Moreover, mid-latitude radial (vertical) p-mode amplitudes are smaller than in the non-rotating case.} 
{Our preliminary results on solar surface convection demonstrate the capability of our model to incorporate realistic physics in rotating convection. This foundation enables future investigations into the surface convection of F-type stars, which rotate significantly faster than G-type stars and possess shallower convection zones. The physical realism of the model also makes it suitable for direct comparison with observational data, including spectral line profiles of F- and G-type stars.}

\titlerunning{Impact of rotation on surface convection}
\authorrunning{Zhang et al.}
\let\linenumbers\relax
\maketitle

\section{Introduction}  \label{sect_intro}

Rotation significantly influences convective motions in stars.
Early observations of sunspots \citep{schwabe1844sonnenbeobachtungen,carrington1859certain}, followed by Doppler measurements of solar spectral lines \citep{leighton1962velocity} and, more recently, helioseismology studies \citep{thompson1996differential,kosovichev1997structure}, have revealed that the Sun exhibits differential rotation. 
In addition to the variation of the angular velocity with latitude, helioseismic inversions also indicate a near-surface shear layer (NSSL)  at the top of the convection zone, where the angular velocity decreases with radius \citep{thompson1996differential,kosovichev1997detection}. Early studies showed that the gradient of the rotation rate with radius is nearly constant across latitudes \citep{corbard2002subsurface,barekat2014radial}. Recent findings from local helioseismology suggest that the NSSL may have a multilayer structure consisting of a deeper small shear layer, a middle strong shear layer, and a gradient variation layer near the surface \citep{soares2024exploring}. The radial gradient of the NSSL can vary over time and its depth changes with latitude, being deeper at lower latitudes than at higher latitudes \citep{antia2022changes}. Variations in angular velocity with height at different latitudes are also inferred from the rotation curves of atmospheric layers associated with different depths in the solar photosphere and chromosphere \citep{rao2024height}.

Numerical simulations provide valuable insight into the dynamics of stars. The first simulations of the solar surface layer with realistic physics can be traced back to the work of \cite{nordlund1982numerical}. Since then, various groups have conducted similar simulations without considering rotation \citep{kim1998hydrodynamic,ludwig1999calibration,stein2000realistic,robinson2003three,freytag2012simulations,tanner2012comparing}. These simulations have shown significant agreement with observations in several aspects, including the superadiabatic layer near the surface \citep{kim1998hydrodynamic}, the radiation intensity of granules, the profile of photospheric lines, and the p-mode frequencies \citep{stein2000realistic,robinson2003three}. Despite these promising results, the impact of rotation on the solar surface layer has remained less explored by high-resolution local simulations.

At larger scales, the effect of rotation on solar convection has been extensively studied using global simulations \citep{brummell1995turbulent,miesch2008structure,brun2011modeling,hotta2014high,matilsky2020revisiting,kapyla2021star,guerrero2022implicit,kapyla2023star}, which typically include the entire convection zone within a spherical shell. The global models have allowed significant progress in explaining differential rotation and meridional circulation in solar convection.
However, they face substantial challenges in the NSSL. Firstly, density and pressure vary by several orders of magnitude from the photosphere to the bottom of the convection zone, making it difficult to accurately resolve processes across different scales and leading to slow thermal relaxation. Secondly, the photosphere can be highly superadiabatic, resulting in inefficient convection. Thirdly, the photosphere is optically thin, meaning that radiative transfer cannot be simply expressed as a diffusion process, making the computation of radiative transfer very time-consuming. Due to these challenges, the photosphere and the NSSL are often excluded from the computational domain in global simulations. Although there have been attempts to include the NSSL, those simulations often show an increase in angular velocity with depth near the surface layer \citep{hotta2019weak}, which is inconsistent with solar observations.

An alternative method for examining the effects of rotation on solar surface convection is the use of local $f$-plane models, whose simulation domain covers a small portion of the sphere.
This approach allows for much higher resolution, enabling one to resolve the small-scale turbulent motions. The impact of rotation has been thoroughly investigated in $f$-plane simulations under idealised conditions \citep{brummell1996turbulent,brummell1998turbulent,chan2001rotating,robinson2020simulating,currie2020convection,cai2022spontaneous,kapyla2024convective}. 
\cite{kapyla2024convective} demonstrated that rotation can limit the extent of Deardorff countergradient layers underneath an extended convective zone such as the one characterising our Sun. Earlier simulations had already confirmed that Reynolds stress between vertical and horizontal flows in a tilted $f$-plane plays a role in driving a convective mean flow \citep{brummell1998turbulent,chan2001rotating}. Shear structures can differ significantly between inefficient and efficient convection. \cite{brummell1998turbulent} observed that in inefficient convection, the zonal flow remains nearly constant throughout the convection zone. In contrast, \cite{chan2001rotating} found that efficient convection, when influenced by a strong rotational effect, can create a retrograde dip in zonal flow near the top of the convection zone. Although simulations estimate the strength of differential rotation to be much weaker than observed, the shear structure qualitatively aligns with the observational result. As solar surface convection transitions from efficient to inefficient convection, simulations with more realistic settings need to be investigated.

The choice of vertical boundary conditions is another important consideration in simulations of stellar surface convection, since it can affect the convective flows and energy transport. The sensitivity of stellar convection simulations to the treatment of vertical boundaries has been demonstrated by \citet{Grimm-Strele+2015}, who systematically compared different boundary conditions within the same numerical model. In local $f$-plane studies of rotating convection, impenetrable and stress-free vertical boundaries have been widely adopted, both in early investigations of rotationally driven mean flows \citep{brummell1996turbulent,brummell1998turbulent,chan2001rotating} and in more recent simulations of rotating compressible convection \citep{robinson2020simulating,kapyla2024convective}. Meanwhile, local simulations targeting stellar surface convection have also employed more open treatments of the vertical boundaries \citep{stein1998simulations,stein2000realistic,Grimm-Strele+2015,belkacem2019pmodes}. In the present work, we adopt open vertical boundaries to allow convective flows to cross the computational boundaries, which is appropriate for our focus on near-surface convection.

Despite progress in rotating convection studies, relevant simulations that incorporate realistic microphysics are still in their early stages. Realistic physics allows for direct comparisons between simulations and observations as done in \cite{boning2021helioseismological} and \cite{georgobiani2007local} who showed how simulations of non-rotating radiative hydrodynamics can help to interpret  results from helioseismology. However, only a few models have attempted to simulate rotating stellar surface convection with realistic microphysics. \cite{robinson2020simulating} considered the conditions of a mid F-type main sequence star and investigated the effect of the Coriolis number for rather high rotation rates for this class of objects in comparison with the non-rotating case. A free-slip closed bottom boundary condition was introduced to confine the simulation domain within affordable limits. Vertical velocity auto-correlations, kinetic energy flux, and turbulent pressure were found to shrink as a function of rotation rate. Recently, \cite{kitiashvili2023leptocline} conducted three-dimensional radiative hydrodynamic (3-D RHD) simulations of solar subsurface dynamics in the presence of rotation in a local domain $80$~Mm wide and $25$~Mm deep, located at $30^{\circ}$ latitude. Their results on the radial variations of the differential rotation and meridional flow profiles are in qualitative agreement with results from helioseismic observations. Their setup was similar to \cite{robinson2020simulating} although a much deeper domain was considered and studied specifically for the observed solar rotation rate. In this paper, we have hence developed a rotating 3-D RHD model of stellar surface convection which is based on the $f$-plane approximation. We report preliminary results on simulating surface convection of the Sun as an example for intermediate-type main sequence stars. 
This provides a unique opportunity to investigate the effects of rotation in 3D radiative hydrodynamic simulations with open vertical boundary conditions and realistic physics on the flow structure of solar granulation and the excitation of p-modes which appear as vertical standing waves in our numerical simulations.
In Sect.~\ref{sect_models} we discuss the physical setup we have assumed for the construction of the numerical models. In Sect.~\ref{sect_results} we present our simulation results.
The cases considered here assume standard simulation box sizes as used in studies of spectroscopy and in the study of solar p-modes. After explaining our procedures for relaxation and 
calculating statistical averages, we present results for simulation boxes at different rotation rates and latitudes in comparison with a non-rotating case. In Sect.~\ref{sect_disc} we present a discussion of our results followed by our conclusions and a summary of perspectives for future work in Sect.~\ref{sect_summary}.

\section{The numerical models}     \label{sect_models}

We have performed numerical simulations with the \textsc{ANTARES} code \citep{Muthsam10a}.
ANTARES is a multi-purpose (radiation) hydrodynamics code which can be applied to investigations of incompressible flows with idealised microphysics \citep{Zaussinger_2011,Zaussinger_2013a,Kupka15a,Zaussinger19a}
as well as to the study of convective stellar envelopes and fully compressible flows with realistic microphysics and (non-)grey radiative transfer \citep{Kupka_2009,Mundprecht_2013,Kupka18b}.
More recent improvements have been summarised in \citet{Grimm-Strele+2015} and \citet{Kostogryz21}, and an up-to-date overview is currently in preparation.

The setup of the initial conditions we assumed is described in \citet{Grimm-Strele+2015}. 
We used Model S \citep{christensen1996modelS}
with a standard solar composition taken from \citet{GN93} to generate the initial stratifications. OPAL tables \citep{1996ApJ...464..943I} 
supplemented by data from \citet{FA2005} for low temperatures are used to compute Rosseland and Planck opacities.
The LLNL equation of state \citep{1996ApJ...456..902R} is used to compute thermodynamical quantities. An opacity binning method
is used to construct non-grey opacity distributions \citep{Muthsam10a} from opacity distribution functions constructed
by \citet{Kurucz2017}.

\subsection{Governing equations}
The equations governing the dynamics of convection in the Sun are:
\begin{align}
    &\partial_t\rho + \nabla\cdot(\rho\boldsymbol{u}) = 0~,\\ &\partial_t(\rho\boldsymbol{u})+\nabla\cdot(\rho\boldsymbol{u}\boldsymbol{u}+pI) = \rho\boldsymbol{g}+\nabla\cdot\tau~,\\
    &\partial_t e +\nabla\cdot(\boldsymbol{u}(e+p))=\rho(\boldsymbol{g}\cdot\boldsymbol{u})+\nabla\cdot(\boldsymbol{u\cdot\tau})+Q_{\mathrm{rad}}~,
\end{align}
where $\rho$ is the plasma density, $\boldsymbol{u}$ is its velocity, $p$ is its pressure, $I$ is the identity matrix, $\boldsymbol{g}$ is the gravitational acceleration, $\tau$ is the viscous stress tensor, $e$ is the energy density and $Q_{\mathrm{rad}}$ is the radiative heating rate, which is computed by solving the stationary radiative transfer equation \citep{Kostogryz21}. 

Due to the low Prandtl number, the viscous stress tensor plays a minor role in the system's dynamics. Instead, damping of small-scale fluctuations is achieved mainly through numerical dissipation introduced by the Weighted Essentially Non-Oscillatory (WENO) method \citep{Muthsam10a}. However, in radiation hydrodynamic simulations of stellar surfaces, this numerical damping is often insufficient to ensure adequate dissipation at small scales. To address this, a Smagorinsky-Lily subgrid-scale turbulence (SGS) model is implemented to approximate momentum and heat transport on unresolved spatial scales \citep{Mundprecht_2013}.

Following previous choices \citep{Muthsam10a}, we use a right-handed coordinate system in which the $x$-direction points into the star, while the horizontal coordinates are defined as the $y$-direction pointing north and the $z$-direction pointing east.

\begin{figure}[ht]
\centering
\includegraphics[width=0.85\columnwidth]{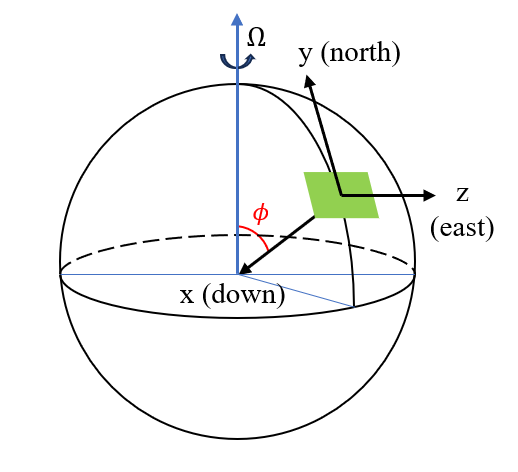}
\caption{The simulations employ a coordinate system based on the $f$-plane (marked diagrammatically in this figure as green area), which is inclined at an angle $\phi$ (colatitude) relative to the (north) pole of the axis around which the system rotates at angular velocity $\Omega$. In this setup, the $x$-axis points toward the center of the sphere, the $y$-axis points northward, and the $z$-axis points eastward.\label{fig:coordinates}
} 
\end{figure}

\begin{figure*}[htb]
     \centering
      \includegraphics[width=0.9\textwidth]{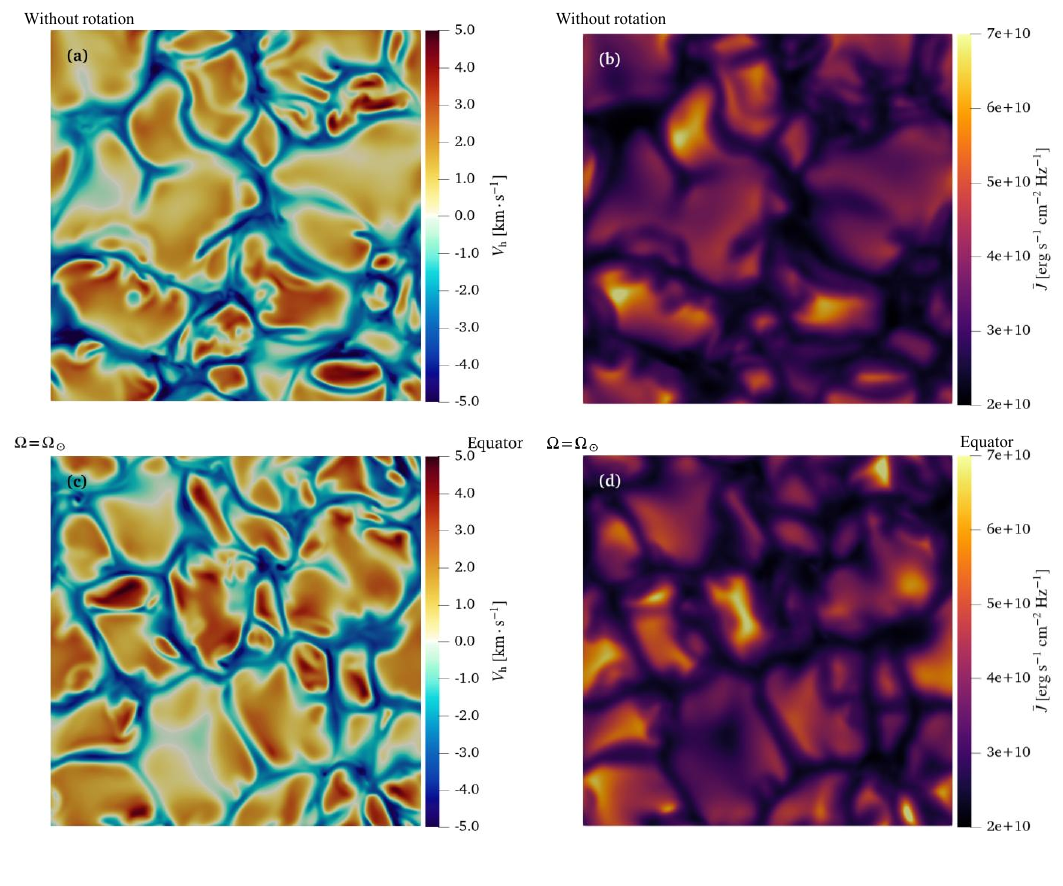}
     \caption{Contour plots of (a,c) vertical velocity and (b,d) mean intensity at height $h=0$~Mm for snapshots of cases A and B3, respectively. Here, the mean intensity $\bar{J}$ is obtained by averaging $J_\nu$ over frequency $\nu$, where $J_\nu=(4\pi)^{-1}\int I_\nu(\boldsymbol{r})d\omega$, with $I_\nu$ denoting the spectral intensity, $\boldsymbol{r}$ the ray direction, $d\omega$ the solid angle.\label{fig:3-D_PROD_Vx_jout}}
\end{figure*}

Because our model incorporates realistic microphysical conditions, it also allows direct comparisons with solar observations. To demonstrate this capability, we present contour plots of vertical velocity and mean intensity at height 0 Mm 
for a snapshot from case~A (Fig.~\ref{fig:3-D_PROD_Vx_jout}(a) and (b), see Table~\ref{tab:parameters} for model parameters). The intensity profile clearly reveals the granular structure of the solar surface. These granules are closely linked to the underlying flow patterns: their bright, broad regions correspond to upward flows, whereas their darker edges align with narrow, downward lanes. The capabilities of ANTARES to recover the statistical properties of granules \citep{Leitner2017}, p-mode driving and damping \citep{belkacem2019pmodes}, and photospheric spectral absorption lines \citep{Kostogryz21} have demonstrated its consistency with earlier findings \citep{stein1998simulations} as well as its potential for yielding new insights. 
To simplify the comparison of our results with stellar structure calculations, the results are displayed in subsequent figures also as a function of height $h=x_{\mathrm{ref}}-x$, where $x_{\mathrm{ref}}$ is the depth at which the mean temperature matches the effective temperature $T_\mathrm{eff}$. Thus, $V_h = - V_x$ and $\langle V_h \rangle = -\langle V_x \rangle$, where $\langle\cdot\rangle$ denotes an averaging operation: upward velocities have a positive sign and downward ones a negative sign in that coordinate system, and outward energy fluxes are positive when displayed as a function of $h$.
Naturally, $\langle V_h^2 \rangle = \langle V_x^2 \rangle$.

\begin{table*}[htbp]
 \centering
 \caption{Summary of the simulations.}  \label{tab:parameters}
 \begin{tabular}{cccccccccccccc}
     \hline\hline
     Case & $\Omega$ & $\Omega$ & $\phi$ & $\langle V_\mathrm{h} \rangle_{\mathrm{dom}}$ & $\langle V_\mathrm{y} \rangle_{\mathrm{dom}}$ & $\langle V_\mathrm{z} \rangle_{\mathrm{dom}}$ & $\langle V_\mathrm{h}^2 \rangle^{1/2}_{\mathrm{dom}}$ & $\langle V_\mathrm{y}^2 \rangle^{1/2}_{\mathrm{dom}}$ & $\langle V_\mathrm{z}^2 \rangle^{1/2}_{\mathrm{dom}}$ & $u_{\mathrm{rms}}$ &
     $H_p$ &${\mathrm{Ro}}_{\mathrm{box}}$ & ${\mathrm{Ro}}_{H_p}$ \\
     & $[\mu\mathrm{rad/s}]$ & [$\Omega_\mathrm{\odot}]$ & $[\mathrm{rad}]$ & $[\mathrm{km/s}]$ & $[\mathrm{km/s}]$ & $[\mathrm{km/s}]$ & $[\mathrm{km/s}]$ & $[\mathrm{km/s}]$ & $[\mathrm{km/s}]$ & $[\mathrm{km/s}]$ & 
     $[\mathrm{km}]$ & & \\
    \hline
    A  & 0 & 0 & - & 0.03 & 0.19 & -0.09 &1.54 &1.38 &1.38 & 2.49 & 859.8 & - &  - \\
    \hline
    B1 & 2.7 & 1 & 0 & 0.03 & -0.01 & 0.09 &1.55 &1.39 &1.39 & 2.50 & 859.7 & 122.0 &  537.7 \\
    B2 & 2.7 & 1 & $\pi/3$ & 0.03 & 0.20 & -0.10 & 1.55 &1.36 &1.37& 2.48 & 859.3 & 121.0 &  533.7   \\
    B3 & 2.7 & 1 & $\pi/2$ & 0.03 & 0.10 & -0.63 &1.55 &1.40 &1.55 & 2.60 & 860.0 & 127.0 & 559.6  \\
 \hline
    C1 & 16.2 & 6 & 0  & 0.03 & 0.07 & 0.12 &1.55 &1.49 &1.53 & 2.64 & 860.3 & 21.5 &  94.8   \\
    C2 & 16.2 & 6 & $\pi/3$ & 0.03 & 0.19 & -0.06 &1.55 &1.40 &1.43& 2.53 & 859.1 & 20.6 &  90.9   \\
    C3 & 16.2 & 6 & $\pi/2$ & 0.03 & 0.08 & -1.56 &1.55 &1.39 &2.12 & 2.97 & 858.9 & 24.2 & 106.8  \\
\hline
    D & 162 & 60 &  0 & 0.01 & 0.01 & 0.00 &1.60 &1.75 &1.74 &2.95 & 860.5 &2.40 & 10.6 \\    
 \hline
 \end{tabular}
\tablefoot{
 All velocity statistics are computed over the entire domain. We denote the mean velocity in the $i$-direction as $\langle V_i \rangle_{\mathrm{dom}}$, and the mean square velocity as $\langle V_i^2 \rangle_{\mathrm{dom}}$, where $i = h, y, z$. The root mean square (rms) velocity in each direction is thus $\langle V_i^2 \rangle^{1/2}_{\mathrm{dom}}$. The total rms velocity $u_\mathrm{rms}$ is defined as $u_\mathrm{rms} = \sqrt{\langle V_\mathrm{h}^2 \rangle_{\mathrm{dom}} + \langle V_\mathrm{y}^2 \rangle_{\mathrm{dom}} + \langle V_\mathrm{z}^2 \rangle_{\mathrm{dom}}}$. ${\mathrm{Ro}}_{\mathrm{box}}$ and ${\mathrm{Ro}}_{H_p}$ are Rossby numbers defined using vertical box scale and the pressure scale height ($H_p$) measured at the bottom of the domain.
}

\end{table*}

\subsection{The $f$-plane approximation}
When considering rotation, the momentum equation takes the following form:
\begin{align}
\partial_{t}(\rho\boldsymbol{u})+\boldsymbol{\nabla}\cdot(\rho\boldsymbol{uu}+p\boldsymbol{I}) + \boldsymbol{f}\times\rho\boldsymbol{u} = \rho\boldsymbol{g}+\boldsymbol{\nabla}\cdot\boldsymbol{\tau}~,
\end{align}
where $\boldsymbol{f}=(-2\Omega\cos\phi,2\Omega\sin\phi,0)$ represents the Coriolis parameter, with $\Omega$ being the angular velocity of the stellar rotation and $\phi$ the colatitude. For simplicity, we assume that $\phi$ is constant throughout the domain, i.~e. the variation of $\boldsymbol{f}$ is ignored. This assumption is known as the f-plane approximation (see \citealt{brummell1996turbulent} and \citealt{chan2001rotating}).

To assess the influence of rotation, we use the Rossby number, a dimensionless parameter defined as 
\begin{align}
    \mathrm{Ro} = \frac{u_{\mathrm{rms}}}{2\Omega L}~,
\end{align}
where $u_\mathrm{rms}$ denotes the temporally and spatially averaged root-mean-square velocity, $\Omega$ is the angular rotation rate, and $L$ is the characteristic length scale of the system. In Table~\ref{tab:parameters}, we introduce two specific versions: $\mathrm{Ro}_{\mathrm{box}}$ and $\mathrm{Ro}_{\mathrm{H_p}}$, which adopt the vertical box scale and the bottom pressure scale height ($H_{p}=P/(\partial_{x}P)$) as $L$, respectively.

For comparison with the non-rotating reference case, Fig.~\ref{fig:3-D_PROD_Vx_jout}(c) and (d) show representative snapshots of the rotating case at the equator with the solar rotation rate. The figures illustrate the instantaneous flow and surface structure obtained when the f-plane approximation is applied to include the effects of rotation. In the rotating case the granular structures appear to be slightly smaller and a bit more ordered along downflow lanes, possibly due to the zonal equatorial flow discussed further below.

\subsection{Setup of the simulations}
We have performed four groups of simulations to examine the effects of varying rotation rates and colatitudes (the parameters of the simulation cases are listed in Table~\ref{tab:parameters}). Group A consists of a reference case without rotation. Group B investigates the solar rotation rate ($\Omega=\Omega_\odot$) at three locations: the pole, the equator, and a colatitude of $\pi/3$. Group C explores a faster rotation rate ($\Omega=6\Omega_\odot$) at the same three positions. Finally, Group D focusses on an ultra-fast rotation rate ($\Omega=60\Omega_\odot$) applied at the pole only. To optimise computational resources, the simulations at Groups C and D were initialised by increasing the rotation rate in the lower rotation rate simulation from Group B.

With the exception of the rotation rate and colatitude, all other parameters remained consistent across the simulation cases. The initial setting is characterised by an effective temperature of $T_{\mathrm{eff}}=5777\ \mathrm{K}$, a top-boundary temperature of $T_{\mathrm{top}}=4350\ \mathrm{K}$, and a gravitational acceleration of $g=274\ \mathrm{m\cdot s^{-2}}$. The computational domain has an aspect ratio of $1:8:8$ in the $x$-, $y$-, and $z$-directions, respectively. The spatial resolution of the simulation grid is $\Delta x=15.4\ \mathrm{km}$ in the vertical direction and $\Delta y=\Delta z=25\ \mathrm{km}$ in the two horizontal directions, resulting in a total grid size of $247\times 240 \times 240$. This corresponds to a physical domain size of $3.79 \times 6.00 \times 6.00 \ \mathrm{Mm^3}$. Despite its modest geometric extent ($3.79\ \mathrm{ Mm}$, corresponding to about $0.54\%$ of the solar radius $R_\odot$), the computational domain encompasses a strongly stratified layer spanning approximately $N_{H_p} \approx 11$ pressure scale heights. The Smagorinsky coefficient is fixed at $c_s=0.1$. Throughout the simulations, the optical Rosseland depth at the upper boundary remains below $\tau\leq 10^{-4}$, and the characteristic vertical sound crossing time (scrt)  across the domain is approximately $5$ minutes.

Periodic boundary conditions are applied in both horizontal directions. In the vertical direction, we adopt the open boundary conditions described as BC 3b by \citet{Grimm-Strele+2015}, where the derivative of velocity with respect to the vertical direction vanishes as
 \begin{align}
\frac{\partial \boldsymbol{u}}{\partial x} = \boldsymbol{0}~.
 \end{align}
In the non-rotating case, these boundary conditions help reduce the impact of shock fronts that propagate upward through the photosphere and exit the simulation domain. At the lower boundary, damping is applied to pressure fluctuations to suppress the formation of artificial shocks that could arise from disturbances generated near this interface \citep{Grimm-Strele+2015}.
 
This setup can generate shear stresses at the lower boundary, potentially inducing rotation-independent horizontal mean flows that must be carefully separated from rotationally driven ones. Using the non-rotating case as a baseline, we isolate rotational effects across different rotation rates and latitudes (Sect.~\ref{sect_disc}). This approach allows robust conclusions to be drawn about the zonal flows, whereas the influence of the boundary conditions limits the conclusions that can be drawn about the meridional flows. An alternative approach would involve using a closed lower boundary with free-slip conditions, as adopted by \citet{robinson2020simulating} and \citet{kitiashvili2023leptocline}. Although such a boundary is free of shear stress at the base, it introduces other nonphysical effects that the current open boundary conditions are specifically designed to avoid. To our knowledge, none of the other vertically open boundary conditions commonly used in numerical simulations of stellar convection are truly stress-free. As a result, the configuration we chose represents a compromise. Placing a closed, stress-free lower boundary well below the convection zone in the radiative region, as in \citet{Kupka18b}, would avoid the limitations introduced by positioning the boundary inside a convective layer, but this is computationally prohibitive in practice for solar simulations that also resolve the physical cooling processes at the solar surface on a grid with sufficiently high spatial resolution. 

\section{Results}     \label{sect_results}

\begin{figure}[!htb]
\centering
\includegraphics[width=0.9\columnwidth]{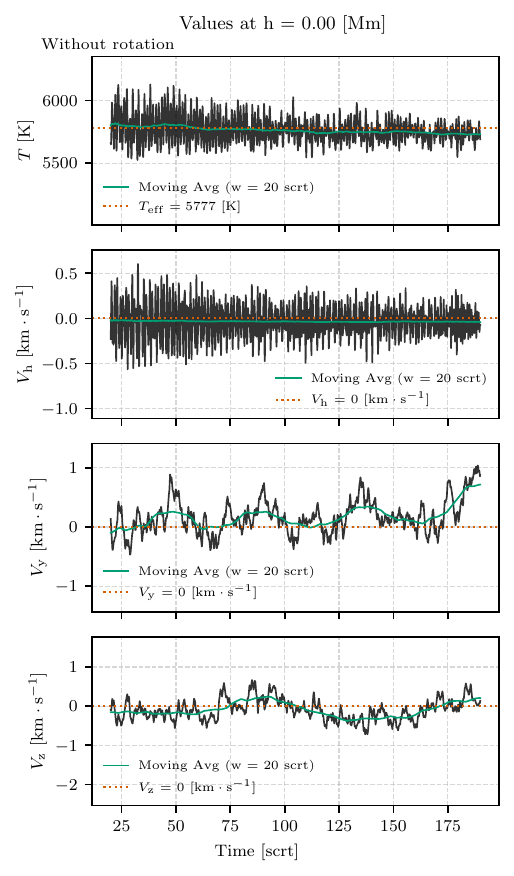}
\caption{Time series of horizontally averaged temperature and velocities at height $h=0$~Mm in the simulation case A (non-rotating case at the pole).\label{fig:3-D_PROD_Values}
}
\end{figure}

\begin{figure}[!htb]
\centering
\includegraphics[width=0.9\columnwidth]{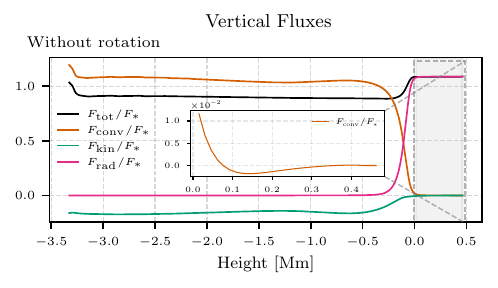}
\caption{Profile of the time-averaged, horizontally averaged vertical flux as a function of height, obtained from the non-rotating simulation (case A). The time average excludes the initial transient phase to ensure statistical representativeness. The inset shows the sign change of $F_{\mathrm{conv}}$ within the solar photosphere (see Table~\ref{tab:parameters}).
 \label{fig:3-D_PROD_Flux}
} 
\end{figure}

\begin{figure*}[!htb]
     \centering
     \includegraphics[width=0.9\textwidth]{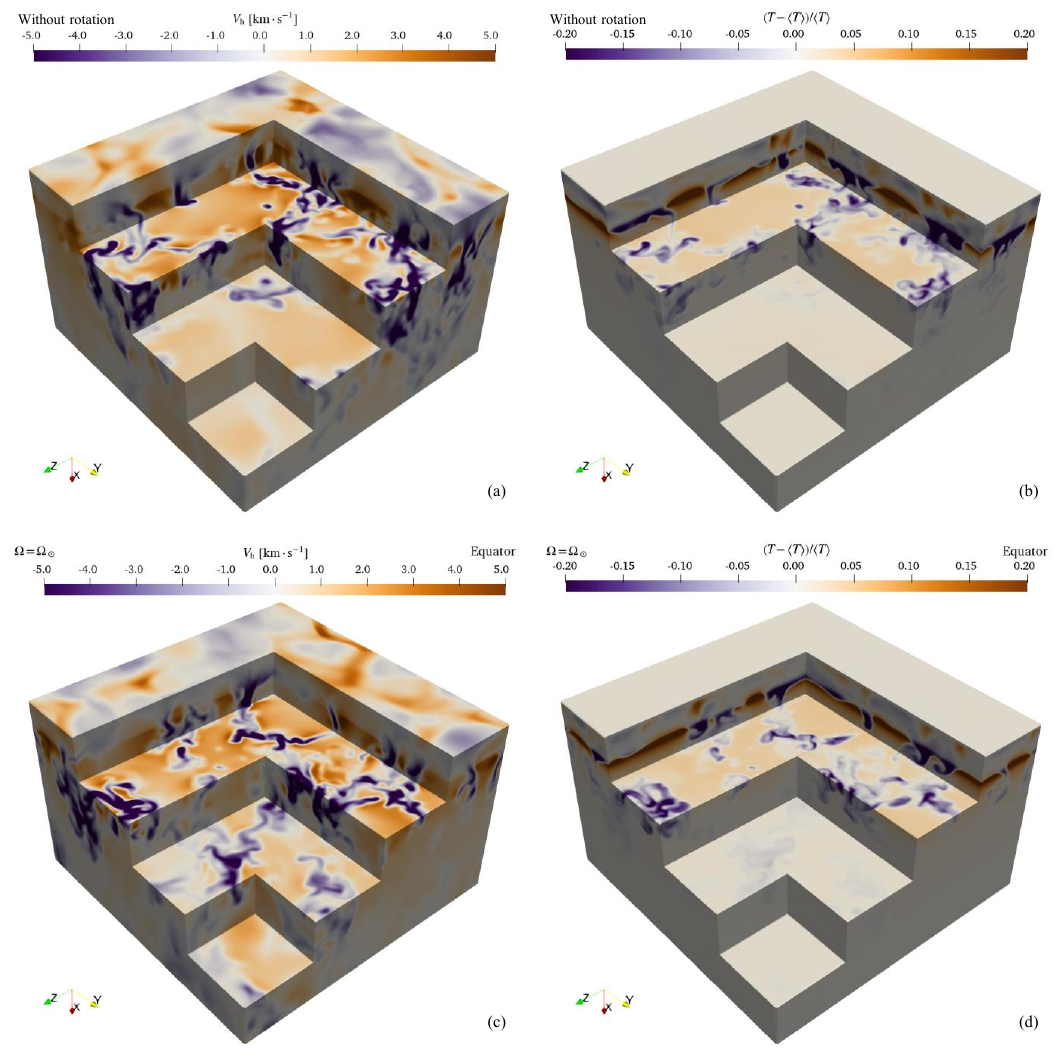}
     \caption{Contour plots of (a,c) vertical velocity $V_h = -V_x$ and (b,d) relative temperature perturbation for snapshots of cases A and B3, respectively. Positive values denote upwards velocities and higher than average temperatures, respectively. \label{fig:3D}}
\end{figure*}

\subsection{Time series and relaxation}   \label{sect_time_ser_rel}

Fig.~\ref{fig:3-D_PROD_Values} presents the time series of the horizontally averaged temperature and velocities from a nonrotating simulation of case A at height $h=0\ \rm{Mm}$, defined as the height for which the time and horizontally-averaged $T$ matches $T_{\mathrm{eff}}$. 
The simulation covers nearly $200$ sound-crossing times (around $16.7$ hours). Following an initial transient phase, the temperature progressively stabilises, reaching a statistically steady state characterised by small fluctuations around the mean. The three components of the horizontally averaged velocity fluctuate around a mean value close to zero. 
In particular, $V_{\mathrm{h}}$ is non-zero and negative, reflecting the dominance of fast, narrow downflows over slow, broad upflows in the horizontal average \citep{stein1998simulations}. As we will discuss in Sect.~\ref{subsect_rotrate}, just below the surface the sign of $V_{\mathrm{h}}$ changes and the granular upflow dominates over the fast and narrow downflows. 
The latter leads to the observed convective blueshift of weak spectral absorption lines with enhanced absorption in the line wings, while the former may at least in part originate from the boundary conditions at the top (see \citealt{asplund2000} for a detailed discussion).
Although the magnitudes of these fluctuations are comparable across all components, their oscillation periods differ.
The time evolution of temperature ($T$) and vertical velocity ($V_{\mathrm{h}}$) reveals characteristic high-frequency p-mode oscillations (periods comparable to the sound crossing time). 
In contrast, the horizontal velocity components ($V_{\mathrm{y}}$ and $V_{\mathrm{z}}$) exhibit longer-period variations. Moving average analysis indicates oscillation periods of approximately $2$ hours for $V_{\mathrm{y}}$ and $6$ hours for $V_{\mathrm{z}}$. 
The height $h=0$~Mm lies within the stably stratified zone, slightly above the interface separating convectively unstable and stable layers. When turbulent flows from the unstable zone penetrate into the stable zone, they excite gravity waves. 
The Brunt-V\" ais\"al\"a frequency, which characterises the frequency of these waves, is defined as 
$N =\sqrt{g(\nabla_{\mathrm{ad}}-\nabla)/H_{p}}$, where $\nabla$ is the actual temperature gradient and $\nabla_{\mathrm{ad}}$ is the adiabatic temperature gradient. 
At $h=0\ \rm{Mm}$, the subadiabatic temperature gradient $\nabla_{\mathrm{ad}}-\nabla$ is approximately $0.1$, resulting in a Brunt-V\" ais\"al\"a frequency of $N\approx 1.4\times 10^{-2}\ \mathrm{s^{-1}}$, which corresponds to a wave period of roughly a few minutes (see also \citealt{Kumar23}) instead of several hours. We further comment on this finding in Sect.~\ref{sect_disc}. 

\begin{figure}[!htb]
\centering
\includegraphics[width=0.9\columnwidth]{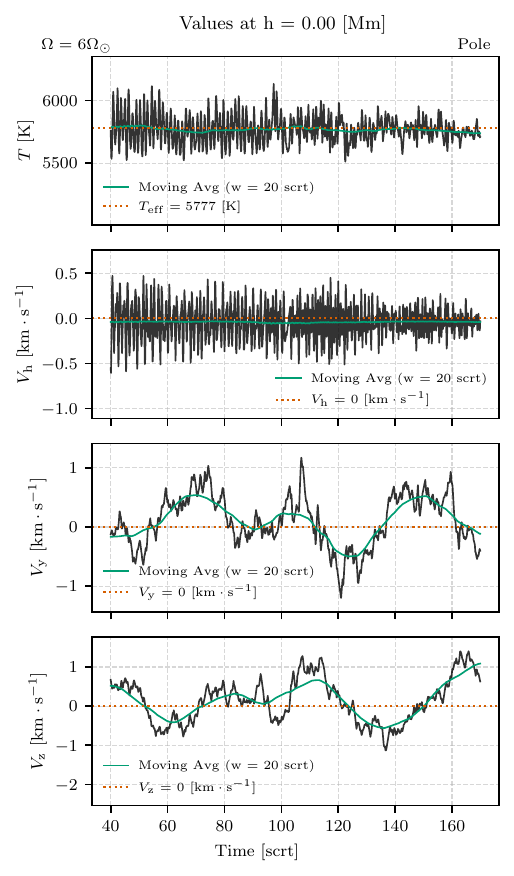}
\caption{Time series of horizontally averaged temperature and velocities at height $h= 0\ \mathrm{Mm}$ for simulation case C1 with $\Omega=6\Omega_\odot$ at the pole.\label{fig:3-D_FPLANE_RO_10_POLE_Values}
} 
\end{figure}

\begin{figure}[!htb]
\centering
\includegraphics[width=0.9\columnwidth]{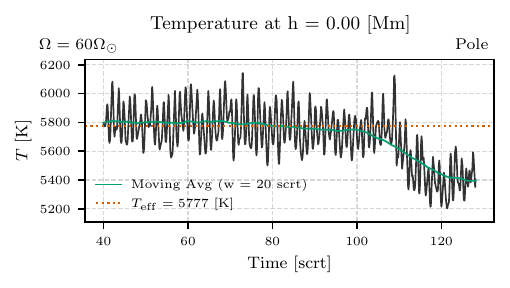}
\caption{Time series of horizontally averaged temperature at height $h= 0\ \mathrm{Mm}$ for simulation case D with $\Omega=60\Omega_\odot$ at the pole.\label{fig:RO_1_T}
} 
\end{figure}

\begin{figure}[!htb]
\centering
\includegraphics[width=0.9\columnwidth]{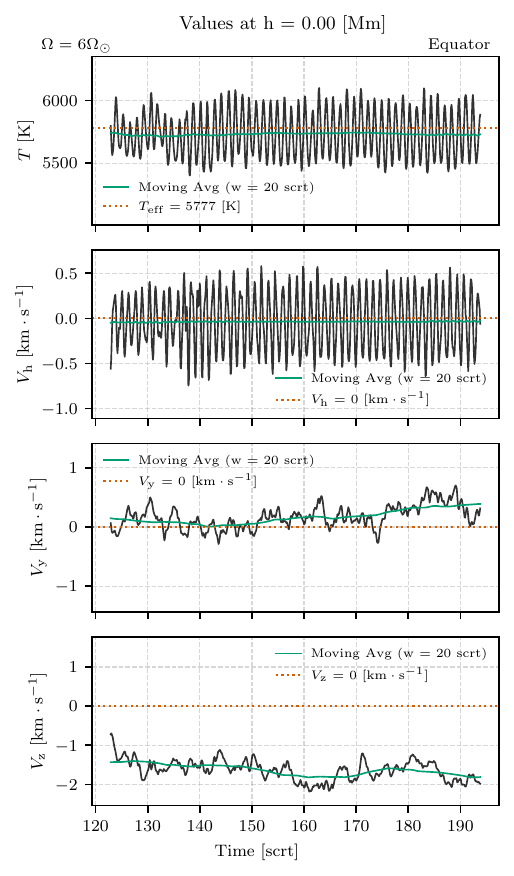}
\caption{Time series of horizontally averaged temperature and velocities at height $h= 0$~Mm for simulation case C3 with $\Omega=6\Omega_\odot$ at the equator. The zonal flow ($V_{\rm{z}}$) shows a clear westward drift, driven by the imposed rotation.\label{fig:3-D_FPLANE_RO_10_EQUATOR_Values}
} 
\end{figure}

\begin{figure*}[!htb]
\centering
\includegraphics[width=0.9\textwidth]{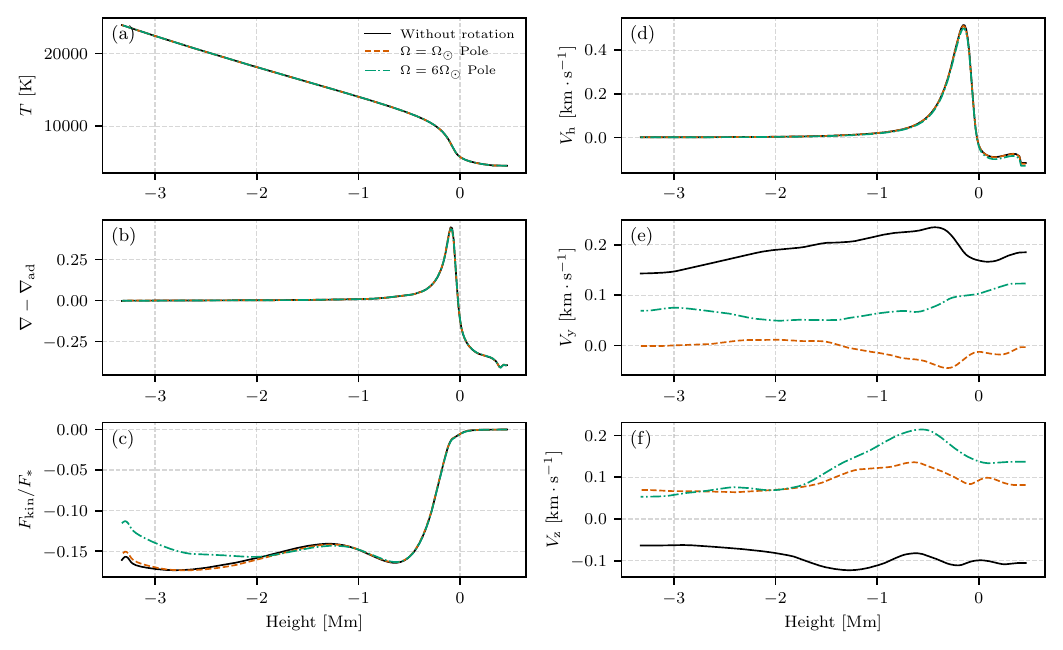}
\caption{Time averages of horizontally averaged fields in cases B1, C1 (polar simulations with different rotation rates), and the non-rotating reference case A: (a) temperature, (b) superadiabatic temperature gradient ($\nabla-\nabla_{\mathrm{ad}}$), (c) flux of kinetic energy, (d) mean vertical velocity, (e) mean y-direction velocity, and (f) mean z-direction velocity. See text for a detailed discussion of particularly the zonal flow.\label{fig:vary_rotation_values}
} 
\end{figure*}

The time- and horizontally-averaged total energy flux in the system is given by
\begin{align}
F_{\mathrm{tot}}=F_{\mathrm{conv}}+F_{\mathrm{kin}}+F_{\mathrm{rad}}~,
\label{eq:eq_ftot}
\end{align}
where the convective (enthalpy) flux $F_{\mathrm{conv}}$, the kinetic energy flux $F_{\mathrm{kin}}$, and the radiative flux $F_{\mathrm{rad}}$ are defined as
\begin{align}
& F_{\mathrm{conv}}= \langle(\rho\varepsilon+p)V_\mathrm{h}\rangle_
\mathrm{t,hor}~,\\
& F_{\mathrm{kin}}= \frac{1}{2}\langle\rho{\boldsymbol{u}}^2V_\mathrm{h}\rangle_\mathrm{t,hor}~,\\
& F_{\mathrm{rad}}=
   \langle K_{\mathrm{rad}}\frac{\partial T}{\partial x}\rangle_\mathrm{t,hor}~ 
=-\langle K_{\mathrm{rad}}\frac{\partial T}{\partial h}\rangle_\mathrm{t,hor}~,
\end{align}
respectively. Here, $\rho\varepsilon+p$ is the enthalpy per unit volume, $K_{\mathrm{rad}}$ is the radiative or conductive coefficient, and the angle brackets with subscripts denote averaging; in particular, $\langle \cdot \rangle_\mathrm{t,hor}$ denotes the average taken over both time and horizontally. 
Each term of Eq.~(\ref{eq:eq_ftot}) therefore represents a time- and horizontally-averaged contribution to the total flux. When the system reaches equilibrium, energy conservation requires that the total flux at every layer satisfies $F_{\mathrm{tot}}=F_{\odot}$, where $F_{\odot}$ denotes the imposed solar flux. Fig.~\ref{fig:3-D_PROD_Flux} shows the averaged energy fluxes as functions of height obtained from the non-rotating case. Below the unstable-stable interface, the stratification is unstable and supports convective motion, whereas above it, the region becomes stably stratified, suppressing convection. The figure clearly shows that convection is the dominant mechanism for energy transport within the convectively unstable zone. In this region, the convective flux often exceeds the total flux, highlighting its efficiency in carrying energy. Additionally, the kinetic energy flux is consistently negative and can reach approximately $20$ percent of the total flux, indicating a significant contribution from the downward flows (constituted of cooler and denser plasma). Throughout the domain, the deviation of the total flux $F_{\mathrm{tot}}$ from the imposed solar flux $F_{\odot}$ remains within $10$ percent. Although complete thermal relaxation has not been achieved, as this would require an up to six times longer simulation time (cf.~\citealt{Kupka17a}), and taking into account the use of realistic microphysics in the simulation, this level of agreement is sufficient for the present study. For rotating cases, the thermal structure remains nearly unchanged, while the kinetic energy flux is more sensitive, which will be discussed in Sect.~\ref{subsect_rotrate} and~\ref{sect_disc}.

To further investigate the flow structures underlying the energy transport, Fig.~\ref{fig:3D} presents snapshots of the vertical velocity and relative temperature perturbation for both the non-rotating case and the equatorial case with solar rotation rate. In the non-rotating case, the snapshot of the vertical velocity component $V_\mathrm{h}$ (Fig.~\ref{fig:3D}(a)) reveals distinct lane-like patterns of strong downward flows within the convection zone. These structures span up to approximately half the width of the simulation domain, or about $3\ \rm{Mm}$, a size corresponding to the largest solar granules. Some of the downflow structures can be traced all the way to the bottom of the simulation domain. Granule-like features are also visible in the contours of the relative temperature perturbation, expressed as $(T-\langle T\rangle_\mathrm{hor})/\langle T\rangle_\mathrm{hor}$ (Fig.~\ref{fig:3D}(b)). The figure illustrates a clear correlation between strong downflows and regions of negative temperature perturbation in the lower convection zone, resulting in a positive convective flux in this region. As the flow crosses the boundary between convectively unstable and stable layers, located near $h=0$~Mm, the temperature perturbation nearly reverses sign. This transition alters the correlation between temperature perturbation and vertical velocity, leading to a reversal in the sign of the convective flux. Consequently, a negative convective flux is observed in the upper stable zone, as shown in Fig.~\ref{fig:3-D_PROD_Flux}. 
The occurrence of smaller up- and downflow structures appears to be also slightly favoured by the rotating case (Fig.~\ref{fig:3D}(c) and (d)) when compared to the non-rotating one (Fig.~\ref{fig:3D}(a) and (b)), although this effect is less pronounced than it is near the solar surface as shown in Fig.~\ref{fig:3-D_PROD_Vx_jout}.

The time evolution series for the rotating cases at the pole and midlatitude ($\phi=0$ and $\phi=\pi/3$) in Groups B and C, illustrated by case C1 in Fig.~\ref{fig:3-D_FPLANE_RO_10_POLE_Values}, show patterns similar to the reference case A. All of these cases show high-frequency oscillations in temperature ($T$) and the vertical velocity component ($V_\mathrm{h}$), along with longer-period fluctuations in the horizontal velocity components ($V_\mathrm{y}$ and $V_\mathrm{z}$). Although the frequency characteristics are consistent across the cases, the amplitudes of $V_\mathrm{y}$ and $V_\mathrm{z}$ fluctuations differ. In contrast, the fastest rotating case, Group D, exhibits a distinct behaviour. Firstly, the horizontal and the total root mean square velocities are clearly larger than those of any of the other simulations. Secondly, the temperature at $h = 0$~Mm begins to diverge significantly from the effective temperature after several hours (Fig.~\ref{fig:RO_1_T}). This indicates a much slower thermal relaxation process induced by the strong rotation driven flows that change the mean heat transport properties of the convection zone. Since the simulation for this case has not yet reached thermal equilibrium, it is excluded from more detailed analyses. 
Compared to the reference case, the cases with moderately and intermediately fast rotation at the equator (an example is given in Fig.~\ref{fig:3-D_FPLANE_RO_10_EQUATOR_Values}) exhibit similar patterns in temperature $T$ and vertical velocity $V_\mathrm{h}$. However, the horizontal velocity components $V_\mathrm{y}$ and $V_\mathrm{z}$ differ significantly. The meridional flow $V_\mathrm{y}$ is weak, while the zonal flow $V_\mathrm{z}$ shows a clear westward drift at height $h=0$~Mm. 

\begin{figure*}[t]
\centering
\includegraphics[width=0.9\textwidth]{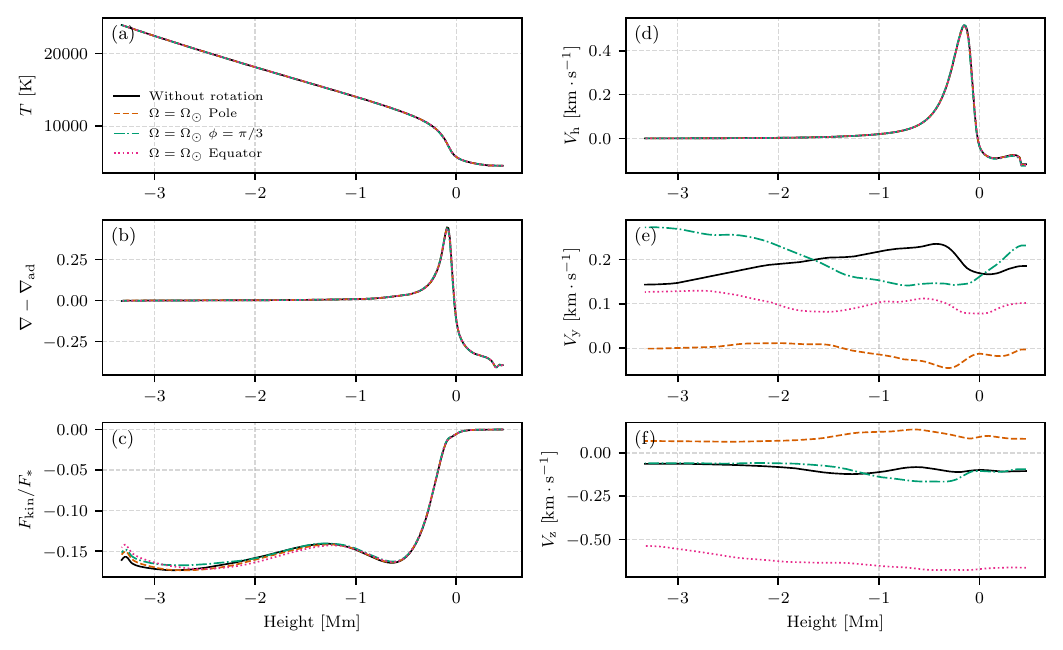}
\caption{Time averages of horizontally averaged fields in cases B1--B3 (solar rotation at different latitudes) and the non-rotating reference case A: (a) temperature, (b) superadiabatic temperature gradient ($\nabla-\nabla_{\mathrm{ad}}$), (c) flux of kinetic energy, (d) mean vertical velocity, (e) mean y-direction velocity, and (f) mean z-direction velocity. 
See text for a detailed discussion of particularly the zonal flow.
\label{fig:vary_location_ro60_values}
} 
\end{figure*}

\subsection{Effects of varying rotation rates and latitudes of the domain} \label{subsect_rotrate}

We begin by comparing cases with different rotation rates at the pole. Fig.~\ref{fig:vary_rotation_values} presents the simulation results for cases A ($\Omega=0$), B1 ($\Omega=\Omega_{\odot}$), and C1 ($\Omega=6\Omega_{\odot}$). In contrast to the rapidly rotating case D, the thermal structures in the moderately and intermediately fast rotating cases B1 and C1 are quite similar to those in the non-rotating case A. The temperature is slightly lower by less than $35\ \mathrm{K}$ in the rotating cases, with the largest difference occurring at the superadiabatic peak, although this is not clearly visible in the figure (panels (a) and (b)). Although the location of this peak remains unchanged, its magnitude slightly decreases with increasing rotation. The dynamic variables reveal more pronounced differences. Notably, the kinetic energy flux $F_{\mathrm{kin}}$ exhibits significant variation near the bottom of the lower convection zone, with its magnitude decreasing as the rotation rate increases (panel (c)). The mean vertical velocity $V_\mathrm{h}$ is nonzero in the upper region of the computational domain (panel (d)), indicating a net flow motion in this region. Above the interface, downward flows dominate, while upward flows are more prominent below it. This asymmetry arises from the open boundary condition applied at the top of the domain, which allows upward-moving convective flows to exit freely, thus enhancing the net downflow in the upper layers under mass conservation above the interface, while it does not alter the well-known convective blueshifts of weak spectral absorption lines \citep{asplund2000} originating from layers underneath it. This is in agreement with earlier simulation results (\citealt{stein1998simulations}, \citealt{asplund2000}). 

\begin{figure*}[t]
\centering
\includegraphics[width=0.9\textwidth]{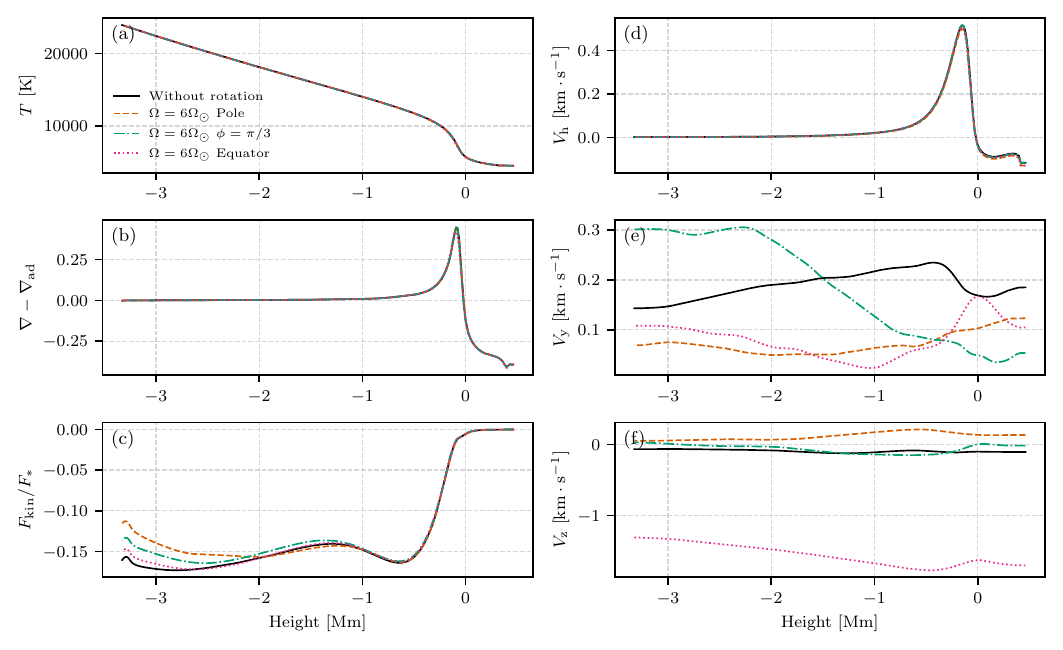}
\caption{Time averages of horizontally averaged fields in cases C1-C3 ($\Omega=6\Omega_\odot$ at different latitudes) and the non-rotating reference case A: (a) temperature, (b) superadiabatic temperature gradient ($\nabla-\nabla_{\mathrm{ad}}$), (c) flux of kinetic energy, (d) mean vertical velocity, (e) mean y-direction velocity, and (f) mean z-direction velocity.\label{fig:vary_location_ro10_values}
} 
\end{figure*}

\begin{figure*}[!htb]
\centering
\includegraphics[width=0.9\textwidth]{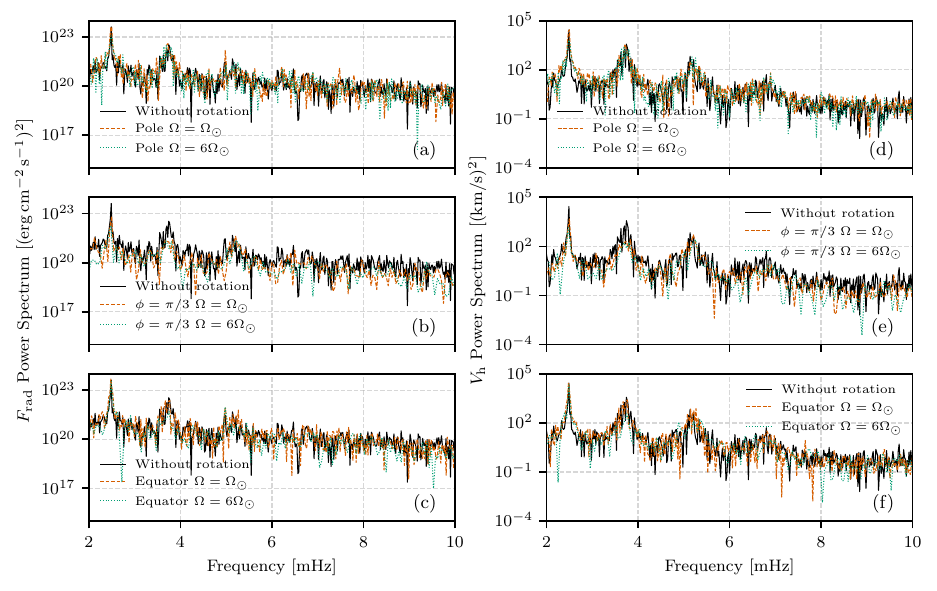}
\caption{Power spectra of horizontally averaged vertical radiative flux (left column) and vertical velocity (right column) at $h=0$~Mm for different colatitudes. From top to bottom: polar latitude, colatitude $\phi=\pi/3$, and equatorial latitude. The different colours and line styles correspond to the different rotation rates.\label{fig:compare_power_spectrum}
} 
\end{figure*}

\begin{figure}[!htb]
\centering
\includegraphics[width=0.95\columnwidth]{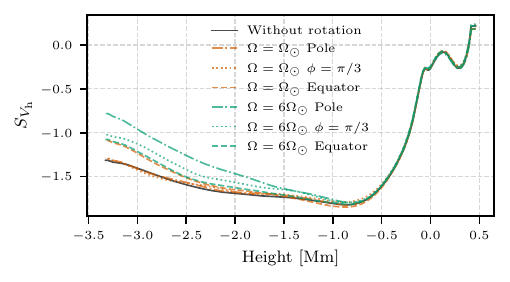}
\caption{Time- and horizontally-averaged skewness of the vertical velocity in cases A, B1--B3, and C1--C3, where the skewness is defined as $S_{V_\mathrm{h}}=\left\langle \frac{\left\langle (V_\mathrm{h}^{\prime})^3\right\rangle_{\mathrm{hor}}}{\left\langle (V_\mathrm{h}^{\prime})^2\right\rangle_{\mathrm{hor}}^{3/2}}\right\rangle_{\mathrm{t}}$, with $V_\mathrm{h}^{\prime}=V_\mathrm{h}-\langle V_\mathrm{h}\rangle_{\mathrm{hor}}$.\label{fig:compare_vh_skew}
} 
\end{figure}

\begin{figure}[htb]
\centering
\includegraphics[width=0.95\columnwidth]{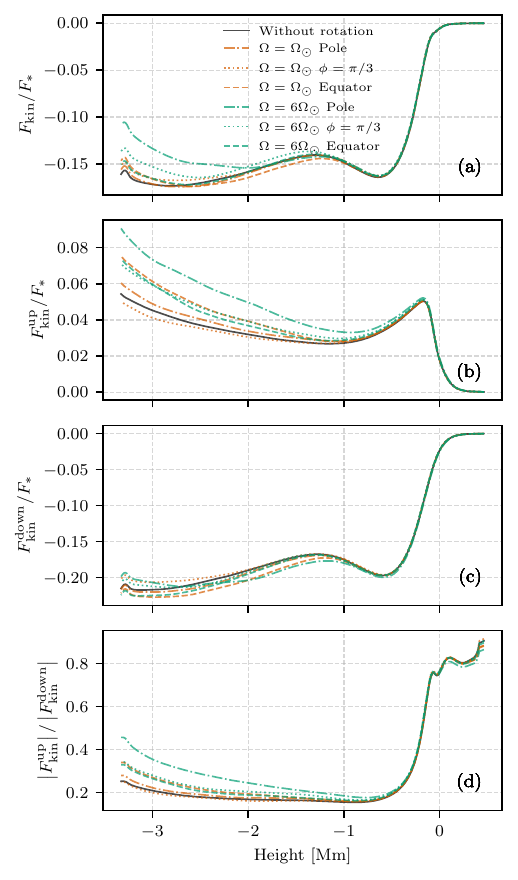}
\caption{Time- and horizontally-averaged normalized kinetic energy flux for (a) the total, (b) upflows ($V_h>0$), and (c) downflows ($V_h<0$), and (d) the ratio of the absolute upflow and downflow contributions, $|F_{\mathrm{kin}}^{\mathrm{up}}|/|F_{\mathrm{kin}}^{\mathrm{down}}|$, in cases A, B1--B3, and C1--C3. Here, $F_{\mathrm{kin}}^{\mathrm{up}}$ and $F_{\mathrm{kin}}^{\mathrm{down}}$ are obtained by masking the corresponding flow regions before averaging over the entire horizontal plane.\label{fig:compare_Fkin_contrib}
} 
\end{figure}

In these three cases, the profile of the mean vertical velocity remains nearly unchanged. In contrast, the mean horizontal velocity exhibits a notable variation (see Fig.~\ref{fig:vary_rotation_values} and Table~\ref{tab:parameters}). As the rotation rate increases from zero to $\Omega_{\odot}$, the magnitude of mean meridional flow $V_\mathrm{y}$ decreases (panel (e)), while that of mean zonal flow $V_\mathrm{z}$ is only weakly affected (panel (f)). The magnitudes of both horizontal velocity components increase, when $\Omega$ further increases from $\Omega_{\odot}$ to $6\Omega_{\odot}$. The root mean square (RMS) velocities show little difference between the non-rotating case A and the weakly rotating case B1. In the intermediately fast rotating case C1, however, the RMS horizontal velocities are noticeably higher. This suggests that intermediately fast rotation enhances the horizontal flow dynamics, even though vertical motions remain largely unaffected. This can also be concluded from the increase in the total RMS velocity $u_{\mathrm{rms}}$ (see Table~\ref{tab:parameters}).

Figures \ref{fig:vary_location_ro60_values} and \ref{fig:vary_location_ro10_values} illustrate the rotational effects at various latitudes for groups B and C, respectively. Consistent with earlier findings, rotation has a minimal influence on the overall thermal structure across latitudes (panels (a) and (b) in both figures). In contrast, the kinetic energy flux $F_{\mathrm{kin}}$ near the bottom decreases with increasing rotation rate (panels (c)). At $\Omega=\Omega_\odot$, the variation of $F_{\mathrm{kin}}$ among latitudes is relatively small, while at $\Omega=6\Omega_\odot$, the reduction is most pronounced at polar regions. For the rotation rates and latitudes considered here, the vertical velocity profiles show little variation with rotation, except for a slight reduction in the peak value at the pole for the $\Omega=6\Omega_\odot$ case (panels (d)). However, notable differences emerge in the zonal flow, particularly at the equator (panels (e) and (f)). At equatorial latitudes, a pronounced retrograde zonal flow develops, with its magnitude increasing almost linearly with height. Previous studies by \cite{chan2001rotating} and \cite{robinson2020simulating} suggest that in deep convection zones, the slope of this increase is approximately twice the rotational rate. In contrast, shallow convection produces a flatter slope. Our simulations, which focus on shallow convection, show a slope less than twice the rotational rate, aligning with the findings of  \cite{robinson2020simulating}. Within the efficient convection zone, the zonal flow speed continues to increase with height until it reaches the inefficient convection zone, where the superadiabatic temperature gradient becomes large, within less than 1~Mm below the optical surface, where $\langle T\rangle_\mathrm{t,hor} \approx T_{\mathrm{eff}}$.

\subsection{The influence of rotation on vertical p-modes}   \label{sect_pmodes}

Figure~\ref{fig:compare_power_spectrum} shows the power spectra of the horizontally averaged vertical velocity and vertical radiative flux ($F_{\rm rad}$) at $h=0$ Mm, computed over the entire duration of the relaxed part of the simulations. Since snapshots were saved every 30 s, the corresponding Nyquist frequency is 16.7 mHz. From these results, a consistent spectral structure is observed across all cases, with prominent peaks appearing around 2.5 mHz, 3.7 mHz, and 5.2 mHz (see Table~\ref{tab:pmode_comparison}). The fitted peak frequencies show little variation with height and we obtain representative global frequencies. Their vertical power and phase profiles indicate zero, one, and two nodes, respectively, consistent with successive radial modes. The frequencies are just slightly larger than those found by \citet{belkacem2019pmodes}, as is to be expected from our vertically slightly shallower numerical simulation domains. The presence of the same peaks in both vertical velocity and radiative flux power spectra confirms that the excited oscillations are associated with both velocity and radiative flux variations.

\begin{table*}[htbp]
\centering
\caption{Comparison of fitted p-mode frequencies ($\nu_0$) and linewidths ($\Gamma$) between $F_{\mathrm{rad}}$ and $V_\mathrm{h}$ variables across different simulations.}
\label{tab:pmode_comparison}
\small
\begin{tabular}{l c c c c c}
\toprule
\multirow{2}{*}{Case} & \multirow{2}{*}{Mode} & \multicolumn{2}{c}{$\nu_0 \pm \delta\nu_0$ [mHz]} & \multicolumn{2}{c}{$\Gamma \pm \delta\Gamma$ [$\mu$Hz]} \\
\cmidrule(lr){3-4} \cmidrule(lr){5-6}
& & $F_{\mathrm{rad}}$ & $V_\mathrm{h}$ & $F_{\mathrm{rad}}$ & $V_\mathrm{h}$ \\
\midrule
\multirow{3}{*}{A} 
 & Mode 1 & $2.486379 \pm 0.000557$ & $2.485781 \pm 0.000424$ & -- & -- \\
 & Mode 2 & $3.739763 \pm 0.003396$ & $3.737007$ & $77.337 \pm 9.537$ & $84.649 \pm 4.467$ \\
 & Mode 3 & $5.157203 \pm 0.006721$ & $5.165849 \pm 0.002333$ & $95.802 \pm 20.090$ & $65.744 \pm 5.405$ \\
\midrule
\multirow{3}{*}{B1} 
 & Mode 1 & $2.489383 \pm 0.000587$ & $2.488816$ & -- & -- \\
 & Mode 2 & $3.723133 \pm 0.002982$ & $3.723335 \pm 0.001893$ & $62.663 \pm 9.121$ & $71.018 \pm 4.310$ \\
 & Mode 3 & $4.983235$ & $5.211832$ & -- & $233.780 \pm 11.743$ \\
\addlinespace
\multirow{3}{*}{B2} 
 & Mode 1 & $2.489673$ & $2.490314$ & -- & -- \\
 & Mode 2 & $3.733726 \pm 0.014123$ & $3.758496 \pm 0.005617$ & $267.101 \pm 39.067$ & $184.233 \pm 16.866$ \\
 & Mode 3 & $5.178311 \pm 0.008817$ & $5.200691$ & $188.598 \pm 27.631$ & $106.620 \pm 8.156$ \\
\addlinespace
\multirow{3}{*}{B3} 
 & Mode 1 & $2.487961 \pm 0.001120$ & $2.488656$ & -- & -- \\
 & Mode 2 & $3.710068$ & $3.720535 \pm 0.001964$ & $125.090 \pm 11.671$ & $72.100 \pm 4.268$ \\
 & Mode 3 & $5.219966 \pm 0.007564$ & $5.198734 \pm 0.002590$ & $143.338 \pm 23.020$ & $110.530 \pm 5.800$ \\
\midrule
\multirow{3}{*}{C1} 
 & Mode 1 & $2.490792$ & $2.492634$ & $30.554 \pm 3.808$ & $27.880 \pm 2.586$ \\
 & Mode 2 & $3.712924$ & $3.727828$ & $129.096 \pm 12.057$ & $88.299 \pm 4.887$ \\
 & Mode 3 & $5.202519 \pm 0.007403$ & $5.218747 \pm 0.003287$ & $97.338 \pm 17.170$ & $99.481 \pm 8.520$ \\
\addlinespace
\multirow{3}{*}{C2} 
 & Mode 1 & $2.473123 \pm 0.006396$ & $2.474520 \pm 0.002565$ & -- & -- \\
 & Mode 2 & $3.662435 \pm 0.014574$ & $3.747254$ & $202.907 \pm 34.534$ & $129.023 \pm 10.752$ \\
 & Mode 3 & $5.234627 \pm 0.006025$ & $5.232439 \pm 0.002326$ & $83.815 \pm 27.194$ & -- \\
\addlinespace
\multirow{3}{*}{C3} 
 & Mode 1 & $2.488755 \pm 0.002979$ & $2.486753$ & -- & -- \\
 & Mode 2 & $3.712642 \pm 0.007614$ & $3.752928 \pm 0.004022$ & $154.389 \pm 26.660$ & $52.745 \pm 6.862$ \\
 & Mode 3 & $4.985255 \pm 0.005012$ & $5.2821880 \pm 0.013195$ & -- & $397.396 \pm 37.434$ \\
\bottomrule
\end{tabular}

 \tablefoot{Mode frequencies ($\nu_0$) and linewidths ($\Gamma$) were obtained from simultaneous multi-height maximum-likelihood Lorentzian fits to the power spectra. For each mode, a global $\nu_0$ and $\Gamma$ were shared across all height layers, while the mode height (H) and background level (B) were determined independently at each height.
Linewidths marked with -- indicate unresolved modes where $\Gamma$ reached the lower boundary limit ($\Gamma_\mathrm{min}$) set by the finite frequency resolution of the time series.
Uncertainties ($\delta \nu_0$ and $\delta \Gamma$) are $1\sigma$ errors derived from the inverse full Hessian matrix or profile likelihood intervals; error values are omitted when Hessian matrix positive-definiteness was not satisfied or when the parameter was boundary-limited.}
 \end{table*}

Some differences are also found between the central frequencies derived from $F_\mathrm{rad}$ and $V_\mathrm{h}$ power spectra (Table \ref{tab:pmode_comparison}). While the vertical velocity directly reflects the oscillatory motions, the radiative flux is additionally affected by thermodynamic fluctuations and radiative transfer. Consequently, even for the same underlying oscillation mode, the spectral peak shapes and relative peak strengths may differ between the two diagnostics. Indeed, comparing the power spectra from the first and second halves of the analysis interval for mode 2 in case C2 shows that both $F_\mathrm{rad}$ and $V_\mathrm{h}$ exhibit enhanced power in the same frequency bins within each half, but with different relative strengths (see Fig.~\ref{fig:robustness_C2_mode2_spectra}). This indicates that discrepancies between the fitted frequencies can arise from the sensitivity of the single-Lorentzian fit to detailed spectral structure. Together with the stochastic nature of mode excitation and the limited duration of the simulations, these differences may lead to different fitted central frequencies.

Comparing different rotation rates and colatitudes, the overall spectral structure remains similar in all cases. No pronounced changes are observed at polar and equatorial latitudes, although a slight reduction in peak amplitudes is visible in the equatorial case with six times the solar rotation rate. By contrast, at the intermediate latitude ($\phi=\pi/3$), a moderate reduction of the peak amplitudes is visible for the dominant modes around 2.5, 3.7, and 5.2 mHz.

\section{Discussion}   \label{sect_disc} 

The 3-D RHD simulations discussed in Sect.~\ref{sect_results} confirm that, at moderate (solar-like) to intermediate (6 times larger than solar) rotation rates, predictions of the mean thermal structure of the solar surface remain rather unaltered when compared to the non-rotating case~A. Variables explicitly depending on velocities are more sensitive to changes in the rotation rate. In particular, at the equator a clearly detectable retrograde zonal flow develops already at solar rotation rates and becomes stronger in magnitude at further enhanced rotation rates. Its increase with height near the solar surface is observed both at the solar and at enhanced rotation rates.

Another phenomenon, which can be read from Figs.~\ref{fig:vary_location_ro60_values} and~\ref{fig:vary_location_ro10_values}, is the influence of rotation on downflows. More specifically, as shown in Fig.~\ref{fig:compare_vh_skew}, the negative skewness indicates an asymmetry between upflows and downflows, with stronger downward velocity fluctuations. When rotation is taken into account, the decrease in the absolute value of the skewness near the bottom suggests a reduced asymmetry between upflows and downflows in the deeper layers, whereas little change is observed in the middle and upper parts of the domain.

For the moderately deep simulation domains considered here rotation leads to a decrease in $F_{\mathrm{kin}}$ as a function of height, in agreement with the findings of \cite{kapyla2024convective}
for simulations that assumed idealised microphysics and probed a variety of rotation rates relevant to the case of our Sun. To further investigate the origin of the reduced kinetic energy flux, we separately analyse the contributions from upflow and downflow regions (see Fig.~\ref{fig:compare_Fkin_contrib}). The contribution from upflows increases with rotation, while the magnitude of the downflow contribution decreases or increases less strongly. As a result, the cancellation between the positive and negative contributions becomes stronger, leading to a reduction of the total kinetic energy flux. 

The effects of solar rotation found for cases B1--B3 and the six times faster rotating cases C1--C3 are less clear for the meridional flow direction, especially for polar and intermediate colatitudes $\phi$. This is due to a horizontal shear forcing already present in the non-rotating case. It originates from shear stresses generated by the vertical boundary conditions. An inspection of the mean vertical and horizontal velocities obtained from the solar granulation simulation with ANTARES discussed in \cite{belkacem2019pmodes} confirms that also their simulation had non-vanishing mean horizontal velocities of the order of $0.2\,\mathrm{km/s}$ for a simulation spanning 11~solar hours. Remarkably, mean horizontal velocities are absent in the ANTARES based simulation of convection in a DA white dwarf \citep{Kupka18b} in the lower half of their simulation domain. The latter was stably stratified and hence closed, free-slip solid vertical boundary conditions were applied at the bottom.

In most 3-D RHD simulations with realistic microphysical conditions, the mean horizontal flows have received less attention: 
 \cite{stein1998simulations}, for example, discuss average horizontal flows in the context of their Fig.~5, but only present results for each flow component rather than their average. Direct comparisons with the simulation run by \cite{Kupka18b} and by \cite{belkacem2019pmodes}, however, corroborate the role of the boundary conditions in this context. It may be tempting to suggest that the longer-period oscillations observed in $V_{y}$ and $V_{z}$ are manifestations of gravity waves or $r$-modes. The time scale for any kind of mode driven at the surface, however, is too short (see Sect.~\ref{sect_time_ser_rel}) and the simulations do not directly connect to the deep interior, which could drive oscillations at the observed time scales, leaving boundary conditions as the only reasonable cause for the observed horizontal background flow already present in case~A. 

\begin{table}[htb]
\centering
\caption{Comparison of Mode 2 amplitudes ($v_{\mathrm{osc}}$) from the $V_\mathrm{h}$ power spectra at $h=0$~Mm across different simulations.}
\label{tab:pmode_mode2amp}
\small
\begin{tabular}{cccccccc}
\hline\hline
 Case & A & B1 & B2 & B3 & C1 & C2 & C3 \\
\midrule
 $v_{\mathrm{osc}}$ & 0.144 & 0.159 & 0.093 & 0.151 & 0.166 & 0.086 & 0.067 \\
\hline
\end{tabular}
\tablefoot{$v_{\mathrm{osc}}=\sqrt{\pi H \Gamma}$ is derived from the fitted mode 2 peak height $H$ and linewidth $\Gamma$ in the $V_\mathrm{h}$ power spectra (see Table \ref{tab:pmode_comparison}). $v_{\mathrm{osc}}$ is given in $\mathrm{km/s}$.}
\end{table} 

The influence of rotation on p-modes is found to be limited, although a moderate damping of the dominant modes is observed at mid-latitude. In particular, the $V_{\mathrm{h}}$ power spectra of cases B2 and C2 exhibit lower mode 2 amplitudes ($v_{\mathrm{osc}}$) than that of case A (Table~\ref{tab:pmode_mode2amp}), together with clearly larger fitted linewidths ($\Gamma$) (Table \ref{tab:pmode_comparison}). Also for $F_{\mathrm{rad}}$ the cases B2 and C2 yield larger linewidths. At the equator, the intermediate-rotating case (C3) shows a slight reduction in the mode 2 peak amplitude (Fig. \ref{fig:compare_power_spectrum}) and a moderate reduction in $v_{\mathrm{osc}}$ (Table \ref{tab:pmode_mode2amp}). However, its short duration and fitted linewidth close to the frequency resolution limit the reliability of the amplitude estimate. Longer simulations are needed to determine whether this reduction reflects a physical effect of rotation. Since our $1 \sigma$ errors are formal outcomes that cannot account for systematic deviations, a comparison with \cite{belkacem2019pmodes} is helpful. For their similar mode 2, which can just be resolved with their simulation length, they obtain $\Gamma \approx 50 \mu{\mathrm{Hz}}$ from a direct mode fitting similar to our approach and $\Gamma \approx 60 \mu{\mathrm{Hz}}$ from an elaborate work integral calculation based on their simulation data. This comparison supports the reliability of the amplitude reductions and linewidth increases found for cases B2 and C2, whereas the corresponding results for cases B1, B3, C1, and C3 are unlikely to be statistically significant. From the comparison with \cite{belkacem2019pmodes} we also conclude that even our slightly longer time series are too short to resolve mode 1 as their work integral calculations imply that time series of several days would be required to do so and the results on its linewidths are not accurate enough for further interpretation. The data on mode 3 was also not further discussed by \cite{belkacem2019pmodes} since it is rather noisy due to strong mode damping, and longer time series would likewise be needed for a more reliable interpretation. Overall, we can nevertheless conclude that the impact of solar-like rotation on p-mode frequencies, amplitudes, and linewidths appears to be small. This indicates that the neglect of rotation is a reasonable first approximation in the previous p-mode analysis of \cite{belkacem2019pmodes}. However, the variations in mode 2 amplitudes and linewidths suggest a possible latitude-dependent rotational effect that deserves further investigation.

Appendix~\ref{sec:app_robustness} assesses the sensitivity of the mean profiles and the mode 2 amplitude in the $V_\mathrm{h}$ power spectra to the averaging interval (first half, second half, and full analysis time). The close agreement of the temperature, mean vertical velocity, and superadiabatic gradient across these intervals indicates sufficient thermal relaxation. The kinetic energy flux shows modest variation, with the largest differences occurring near the bottom of the simulated convection zone. The mean horizontal flows vary more in magnitude while keeping their directions. The relative magnitudes among the cases reported in the main text are also robust, except for the mean zonal flow in A and B1, which have nearly identical RMS amplitudes over the full window.

For mode 2 in the $V_\mathrm{h}$ power spectra, the amplitude at $h = 0$~Mm is lower in B2 than in A in both halves of the time series, with the reduction varying from about $27.9\%$ to $43.6\%$ (see Table~\ref{tab:mode2_robustness}). Moreover, at the solar rotation rate, the mode 2 amplitude remains smallest at intermediate latitude across all three intervals, indicating a latitude-dependent rotational effect despite stochastic variability. At six times the solar rotation rate, the mode 2 amplitude obtained from the full time series peaks at the pole and reaches a minimum at the equator, but some poorly constrained fits to the two half-series prevent us from establishing a robust latitude dependence. Overall, the main structural and mode 2 trends hold across averaging windows, while finite simulation duration limits tighter constraints on weaker or higher-rotation signals.

\section{Conclusions}      \label{sect_summary}

In this study, we developed a rotating radiative hydrodynamic model on an f-plane using the ANTARES code \citep{Muthsam10a}. We tested the model through simulations for various latitudes and rotational rates, focusing on the solar surface layer. Our results show that rotation has a limited impact at the solar rotational rate but becomes increasingly influential as the rotation rate rises. Within the range of rotation rates investigated, convection dominates on convective turnover timescales, leaving the instantaneous convective structures largely unchanged, whereas systematic rotational effects over longer timescales are more clearly reflected in the mean flows. At the equator, rotation induces a nearly linear increase in zonal flow speed with height in the convection zone. The slope of this increase is significantly less than twice the rotation rate, in contrast to the results of deep convection simulations reported by \citet{chan2001rotating} and \citet{robinson2020simulating}. \citet{robinson2020simulating}, however, also observed a flatter slope for shallow convection layers. This aligns with our results from solar surface simulations.

\begin{table}[htb]
\centering
\caption{Global and local Rossby numbers together with $u_\mathrm{rms}$.}
\label{tab:Ro_urms}
\footnotesize
\setlength{\tabcolsep}{4pt}

\begin{tabular}{lccccccc}
    \hline\hline
    Case & $u_{\mathrm{rms}}$ & $\mathrm{Ro}_{\mathrm{box}}$ & $\mathrm{Ro}_{H_p}$ & $u_{\mathrm{rms,bot}}$ & $\mathrm{Ro}_{\mathrm{bot}}$ & $u_{\mathrm{rms,phot}}$ & $\mathrm{Ro}_{\mathrm{phot}}$ \\
         & $[\mathrm{km/s}]$ & & & $[\mathrm{km/s}]$ & & $[\mathrm{km/s}]$ & \\
    \hline
    A & 2.49 & - & -& 0.84 & - & 4.05 & - \\
    \midrule
    B1 & 2.50 & 122.0 & 537.7 & 0.85 & 182.1 & 4.04 & 4561.2 \\
    B2 & 2.48 & 121.0 & 533.7 & 0.85 & 183.8 & 4.03 & 4553.8 \\
    B3 & 2.60 & 127.0 & 559.6 & 1.05 & 227.1 & 4.13 & 4635.8 \\
    \midrule
    C1 & 2.64 & 21.5 & 94.8 & 0.93 & 33.4 & 4.22 & 791.3 \\
    C2 & 2.53 & 20.6 & 90.9 & 0.92 & 33.0 & 4.08 & 774.0 \\
    C3 & 2.97 & 24.2 & 106.8 & 1.59 & 57.1 & 4.39 & 829.2 \\
    \hline
\end{tabular}

\tablefoot{
$u_{\mathrm{rms}}$ is the domain-averaged RMS velocity; $u_{\mathrm{rms, bot}}$ and $u_{\mathrm{rms, phot}}$ are local RMS velocities at the bottom and the photosphere ($0\,\mathrm{Mm}$). $\mathrm{Ro}_{\mathrm{box}}$ and $\mathrm{Ro}_{H_p}$ follow the previous definitions (box scale and bottom $H_p$ with domain $u_{\mathrm{rms}}$), while $\mathrm{Ro}_{\mathrm{bot}}$ and $\mathrm{Ro}_{\mathrm{phot}}$ are the local Rossby numbers at each level.} 

\end{table}

Rotation also significantly affects the kinetic energy flux near the bottom of the convection zone. This effect is more pronounced at higher rotation rates, when the Rossby number is smaller. At greater depths, a larger pressure scale height reduces the local Rossby number, even when using local RMS velocities (Table \ref{tab:Ro_urms}). In agreement with such a lowering of the (local) Rossby number at the bottom, the rotational forces increase relative to the buoyancy forces, which may explain the enhanced influence of rotation on the kinetic energy flux in that region. This effect is likely also relevant with respect to the expected formation of Deardorff countergradient layers and their relative sizes in rotating convection (see \citealt{kapyla2024convective}). However, even at six times the solar rotation rate, the Rossby number remains well above unity, suggesting that the simulations do not reach a strongly rotationally constrained convective regime.

Rotation reduces the absolute value of the vertical velocity skewness, indicating a weaker asymmetry between upflows and downflows. This is accompanied by more balanced kinetic energy flux contributions from upflows and downflows, leading to a reduced magnitude of the total kinetic energy flux. Both moderate (solar) and intermediate (six-times solar) rotation produce only limited effects on the overall spectral structure and frequencies of the excited p-modes. However, the mode 2 amplitudes and linewidths suggest a possible latitude-dependent rotational effect, particularly at the solar rotation rate.

Our results demonstrate the capabilities of our rotating 3-D RHD model, but are preliminary in the sense that in spite of very long simulation durations of up to 16 solar hours a residual mean horizontal flow was detected in each of our cases that was found to be of a size comparable to the meridional flow component at moderate (solar) to intermediate (6 times solar) rotation rates. The origin of this was traced back to the assumptions about the open vertical boundary conditions, which had to allow a compromise between high resolution, simulation box depth, and relaxation time. As this forcing is stochastic rather than continuous, the best countermeasure appears to be much wider simulation boxes. The feasibility of such studies with ANTARES has been demonstrated in the context of granulation by \cite{Leitner2017} who used 18~Mm wide simulation boxes but for simulation run times of at most a few solar hours.

In future work, we plan to extend the present study on the basis of wide simulation boxes and we also intend to  investigate F-type stars, which rotate significantly faster than G-type stars and possess relatively shallow surface convection zones. Given its realistic physical framework, our model is well-suited for direct comparison with observational data, including spectral line profiles of F-type stars.

\begin{acknowledgements}
The Austrian Science Fund (FWF) provided support under projects P~33140-N (F.K., D.F., and A.C.), 
P~35485-N (Y.Z., F.K., D.F., O.K.), and 10.55776/PAT1338425 (F.K. and D.F.). 
Y.Z. and T.C. were supported by NSFC (No. 12173105) and the Guangdong Basic and Applied Basic Research Foundation (No.2024A1515012239), and Y.Z., T.C., K.L.C. were supported by the Science and Technology Development Fund, Macau SAR (No. 0147/2023/RIA3).
F.K., D.F., and O.K. are thankful for hospitality provided by the Wolfgang Pauli Institute, Vienna, and gratefully acknowledge the Faculty of Mathematics at the University of Vienna for granting them a Senior Research Fellow status. Computing time has been provided by the projects p70950, p71848, and p72027 at the Vienna Scientific Cluster (VSC) and by a Pathways computing project granted with request number AST22023 at TACC. We are grateful to M.~H. Montgomery, Univ. of Austin, Texas, for insightful discussions on stellar models. 
\end{acknowledgements}

\bibliographystyle{aa}
\bibliography{references} 

\clearpage
\appendix
\section{Comment on the robustness of the statistical averages and p-mode analysis}
\label{sec:app_robustness}
\begin{figure*}[t]
\centering

\includegraphics[width=0.9\textwidth]{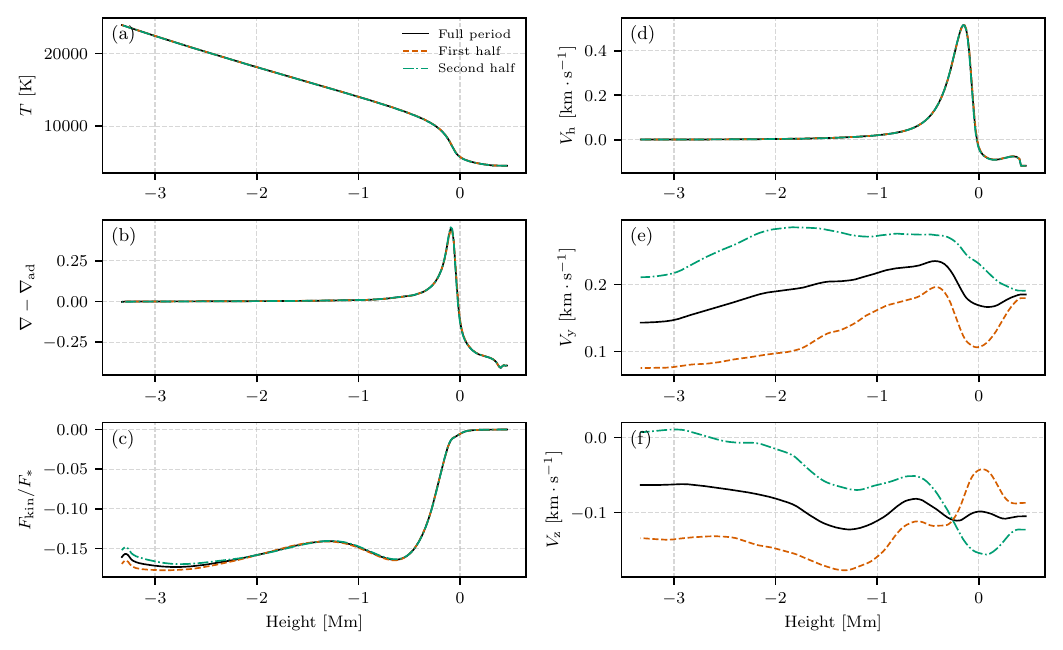}

\caption{Horizontally averaged fields in the non-rotating reference case A averaged over the first half, second half, and full time interval: (a) temperature, (b) superadiabatic temperature gradient ($\nabla-\nabla_{\mathrm{ad}}$), (c) flux of kinetic energy, (d) mean vertical velocity, (e) mean y-direction velocity, and (f) mean z-direction velocity.} 
\label{fig:robustness_caseA}
\end{figure*}

\begin{figure*}[t]
\centering

\includegraphics[width=0.9\textwidth]{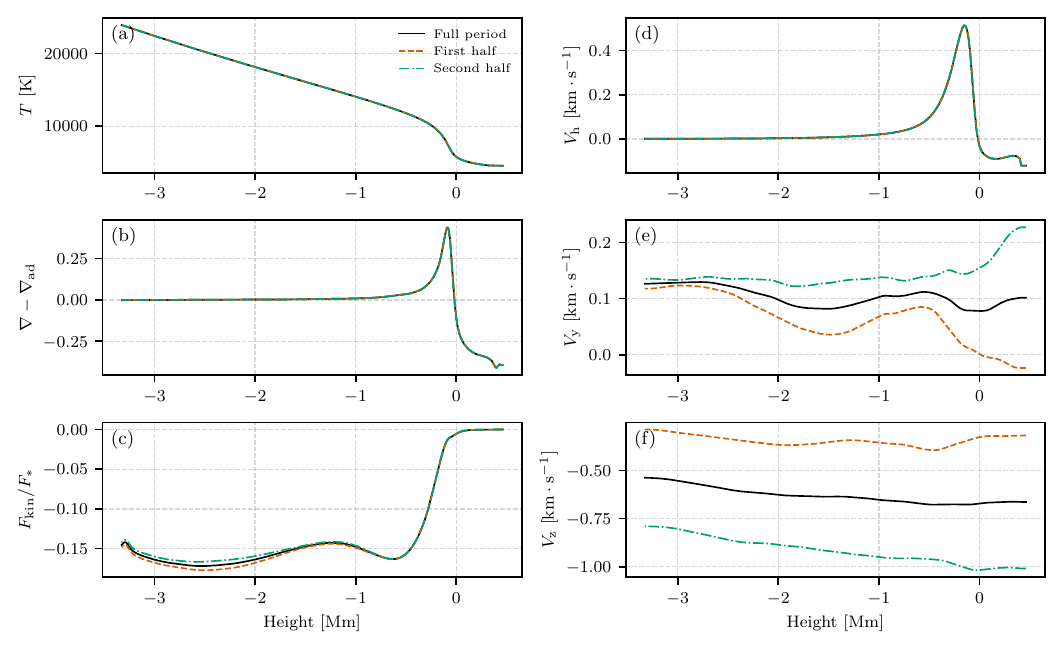}

\caption{Horizontally averaged fields in the solar-rotating equatorial case B3 averaged over the first half, second half, and full time interval: (a) temperature, (b) superadiabatic temperature gradient ($\nabla-\nabla_{\mathrm{ad}}$), (c) flux of kinetic energy, (d) mean vertical velocity, (e) mean y-direction velocity, and (f) mean z-direction velocity.}
\label{fig:robustness_caseB3}
\end{figure*}

To assess the sensitivity of the mean profiles to the choice of averaging interval, we computed time averages over the full analysis interval and over its first and second halves for cases A, B1--B3 and C1--C3. Figures~\ref{fig:robustness_caseA} and ~\ref{fig:robustness_caseB3} illustrate these comparisons for non-rotating case A and solar-rate equatorial case B3, respectively. Case D was excluded because it had not reached thermal equilibrium.

In all seven cases, the profiles of temperature, superadiabatic gradient, and mean vertical velocity are nearly indistinguishable across the three averaging intervals. Variations in the kinetic energy flux are also relatively modest. Across the full vertical domain, its RMS value differs from the full-interval result by less than $3.2\%$ in all cases (see Table~\ref{tab:rms_roustness}), while its overall vertical profile remains largely unchanged (see Figs.~\ref{fig:robustness_caseA} and ~\ref{fig:robustness_caseB3}). Moreover, the RMS values of the kinetic energy flux in cases C1--C3 remain lower than those in case A across all three averaging intervals. 

The mean horizontal flows are more sensitive to the averaging interval, but their directions are broadly consistent across the intervals. Despite differences in magnitude, the $V_\mathrm{z}$ curves averaged over different time windows in the equatorial case are nearly parallel (see Fig.~\ref{fig:robustness_caseB3}), showing a variation with height whose slope is less than $2\Omega$ for case B3. The quantitative comparisons of the mean horizontal flow magnitudes discussed in the main text remain consistent (see Sect.~\ref{subsect_rotrate} and Table~\ref{tab:rms_roustness}). The only exception concerns the relative magnitudes of the mean $V_\mathrm{z}$ in cases A and B1, whose ordering is reversed between the two half intervals. However, their RMS values differ by less than $1\%$ over the full analysis interval. 

\begin{table}

\caption{RMS values of the mean horizontal velocity profiles and the kinetic energy flux profile obtained over different time intervals.}
\label{tab:rms_roustness}

\centering
\begin{tabular}{llccc}
\hline\hline
Case & Interval    & $V_\mathrm{y}$   & $V_\mathrm{z}$   & $F_\mathrm{kin}$ \\
     &             & $[\mathrm{km/s}]$ & $[\mathrm{km/s}]$ & $\times 10^{9}~[\mathrm{erg~{cm}^{-2}~s^{-1}}]$ \\
A    & Full        & 0.19 & 0.09 & 8.96 \\
     & First half  & 0.13 & 0.13 & 9.06 \\
     & Second half & 0.26 & 0.07 & 8.86 \\
\midrule
B1   & Full        & 0.02 & 0.09 & 8.97 \\
     & First half  & 0.03 & 0.03 & 8.91 \\
     & Second half & 0.02 & 0.16 & 9.03 \\

B2   & Full        & 0.21 & 0.10 & 8.81 \\
     & First half  & 0.20 & 0.15 & 8.83 \\
     & Second half & 0.22 & 0.07 & 8.79 \\

B3   & Full        & 0.10 & 0.63 & 8.94 \\
     & First half  & 0.08 & 0.34 & 9.10 \\
     & Second half & 0.14 & 0.92 & 8.78 \\
\midrule
C1   & Full        & 0.08 & 0.13 & 8.44 \\
     & First half  & 0.08 & 0.04 & 8.19 \\
     & Second half & 0.07 & 0.24 & 8.71 \\

C2   & Full        & 0.21 & 0.08 & 8.55 \\
     & First half  & 0.24 & 0.16 & 8.57 \\
     & Second half & 0.18 & 0.06 & 8.54 \\

C3   & Full        & 0.09 & 1.57 & 8.86 \\
     & First half  & 0.07 & 1.37 & 8.91 \\
     & Second half & 0.14 & 1.77 & 8.82 \\
\hline
\end{tabular}

\tablefoot{The RMS values are calculated over the full vertical domain from the time-averaged profiles, i.e., $Q_\mathrm{rms}=\sqrt{N_x^{-1}\sum_{i=1}^{N_x}{\langle Q\rangle}^2_\mathrm{t, hor}}$, where $N_x$ is the number of vertical grid points.}

\end{table} 

To assess the sensitivity of the Mode 2 amplitudes to the selected time interval, we repeated the fitting procedure separately for the first and second halves of the time series for all cases considered in Table~\ref{tab:pmode_mode2amp}. The resulting amplitudes at $h=0$~Mm are listed in Table~\ref{tab:mode2_robustness}.

Compared with case A, the amplitude in case B2 is reduced by $35.9\%$, $43.6\%$, and $27.9\%$ for the full time series, the first half, and the second half, respectively. Furthermore, among the cases at the solar rotation rate, B2 consistently exhibits the smallest amplitude in all three time intervals. These results suggest a latitude-dependent rotational effect on the Mode 2 amplitude, although the magnitude of the reduction remains subject to statistical uncertainty.

At six times the solar rotation rate, the fitted amplitudes are more sensitive to the selected time interval. In particular, the fitted linewidth in case C2 reaches its lower bound in both halves, while the fitted peak height in case C3 is nearly zero in the second half. Consequently, no firm conclusion regarding the latitudinal dependence can be drawn for these cases.

\begin{table}
\caption{Fitted Mode 2 velocity amplitudes ($v_\mathrm{osc}$) 
from the $V_\mathrm{h}$ power spectra at $h=0$~Mm 
for the full time series and its first and second halves. $v_{\mathrm{osc}}$ is given in $\mathrm{km/s}$.}
\label{tab:mode2_robustness}
\centering

\begin{tabular}{lccc}
\hline\hline
Case & Full & First half & Second half \\
\hline
A  & 0.144 & 0.149 & 0.143 \\
\hline
B1 & 0.159 & 0.184 & 0.127 \\
B2 & 0.093 & 0.084 & 0.103 \\
B3 & 0.151 & 0.131 & 0.183 \\
\hline
C1 & 0.166 & 0.165 & 0.176 \\
C2 & 0.086 & 0.128\tablefootmark{a} 
           & 0.028\tablefootmark{a} \\
C3 & 0.067 & 0.060 & --\tablefootmark{b} \\
\hline
\end{tabular}

\tablefoot{
\tablefoottext{a}{The fitted linewidth reaches its lower bound,
making the amplitude estimate uncertain.}
\tablefoottext{b}{The amplitude cannot be reliably determined
because the fitted peak height is nearly zero.}
}
\end{table}

\begin{figure}[htbp]
    \centering
    
    \includegraphics[width=0.95\columnwidth]{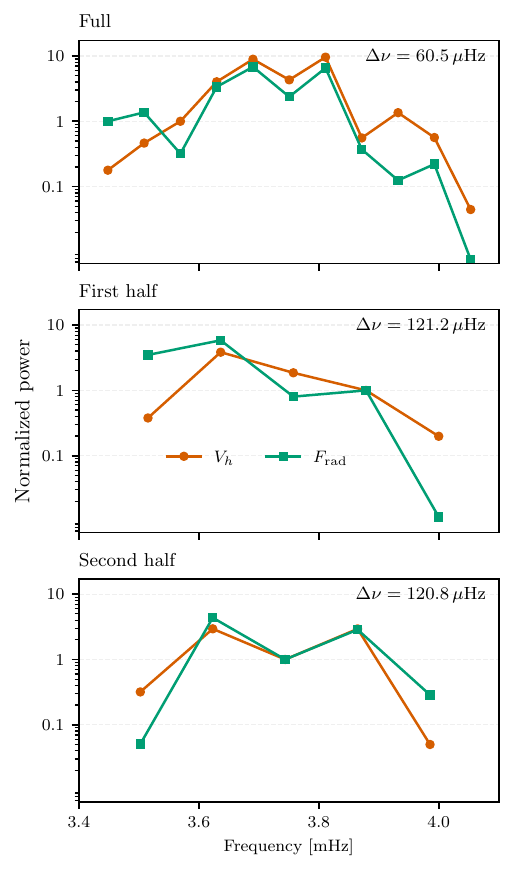}
    
    \caption{Normalized power spectra of $F_{\rm rad}$ and $V_h$
    at $h=0$~Mm around mode 2 for the mid-latitude case C2, obtained from the full
    analysis interval (top), its first half (middle), and its
    second half (bottom). Each spectrum is normalized by its
    median power within the frequency range of 3.4--4.1\,mHz.}
    \label{fig:robustness_C2_mode2_spectra}
\end{figure}

To address the differences between the mode frequencies inferred from $F_\mathrm{rad}$ and $V_\mathrm{h}$, we compare their power spectra at $h=0$~Mm over the full analysis interval as well as its first and second halves. As an illustrative example, Fig.~\ref{fig:robustness_C2_mode2_spectra} shows the results for mode 2 in case C2. Over the full interval, both spectra exhibit enhanced power in the same frequency range, with two common local maxima near 3.69 and 3.81~mHz, although their relative peak strengths differ. Similar agreement is found in the first half near 3.64~mHz and in the second half near 3.62 and 3.86~mHz. Although the spectral structure varies between time intervals, the power enhancements in $F_\mathrm{rad}$ and $V_\mathrm{h}$ occur at consistent frequencies within each interval. This suggests that the differences in the fitted frequencies reported in Table~\ref{tab:pmode_comparison} may arise from the different relative power levels at individual frequency bins and the sensitivity of the single-Lorentzian fit to the detailed spectral structure, rather than necessarily indicating distinct underlying oscillation modes.

Overall, these comparisons suggest that the main conclusions of this study are robust to the choice of the averaging interval. Although the magnitudes of the mean horizontal flows and the p-modes exhibit some temporal variability, the main trends identified in the full-interval analysis persist. However, a qualitative assessment of the latitude dependence of the p-mode amplitude at higher rotation rates requires longer time series.

\end{document}